\documentclass[11pt]{article}
\usepackage{amsmath}
\usepackage{amsthm}
\usepackage{amssymb}
\usepackage{url}
\usepackage[final]{showkeys}
\usepackage[dvipsnames]{xcolor}
\usepackage{graphicx}
\usepackage{bm}

\usepackage[margin=1in]{geometry}

\usepackage{titlesec}

\titlespacing*{\section}{0pt}{11pt plus 2pt minus 2pt}{8pt plus 1pt minus 1pt}
\titlespacing*{\subsection}{0pt}{9pt plus 2pt minus 2pt}{6pt plus 1pt minus 1pt}

\usepackage[vlined]{algorithm2e}

\usepackage{fullpage}

\usepackage{stmaryrd}

\usepackage[colorlinks=true, allcolors=blue]{hyperref}

\usepackage{latexsym}

\newtheorem{theorem}{Theorem}[section]
\newtheorem{lemma}[theorem]{Lemma}

\newtheorem{corollary}[theorem]{Corollary}
\newtheorem{definition}[theorem]{Definition}

\newtheorem{notation}[theorem]{Notation}

\newtheorem{fact}[theorem]{Fact}

\newcommand{\AppendixBanner}{\hbox to \textwidth{\leaders\hbox{\rule[.55ex]{1em}{0.5pt}}\hfill
    \enspace\textbf{APPENDIX}\enspace
    \leaders\hbox{\rule[.55ex]{1em}{0.5pt}}\hfill
  }}

\makeatletter
\def\ps@appendix{\let\@mkboth\markboth
  \def\@oddhead{\AppendixBanner}\def\@evenhead{\AppendixBanner}\def\@oddfoot{\hfil\thepage\hfil}\def\@evenfoot{\hfil\thepage\hfil}}
\makeatother

\usepackage{xpatch}
\makeatletter
\xpatchcmd{\proof}{\itshape}{\normalfont\bfseries}{}{}
\xpatchcmd{\proof}{\@addpunct{.}}{\@addpunct{:}}{}{}
\makeatother

\usepackage{tikz}
\usetikzlibrary{arrows.meta,decorations.pathreplacing}
\tikzset{
  lp table/.style={draw=black!85, line width=.45pt},
  lp occupied/.style={fill=black!9},
  lp highlighted/.style={fill=black!23},
  lp arrow/.style={-{Stealth[length=2mm,width=1.5mm]},line width=.7pt},
  lp boundary/.style={densely dashed,line width=.65pt},
  lp brace/.style={decorate,decoration={brace,amplitude=3pt}},
  lp note/.style={font=\small},
  lp home/.style={circle,fill=white,draw=black,inner sep=0pt,minimum size=3pt,line width=.55pt}
}
\newcommand{\lpcell}[4][]{\draw[lp table,#1] (#2,#3) rectangle ++(1,.55);
  \node at ({#2+.5},{#3+.275}) {#4};}

\title{\vspace*{-1cm}Simple analyses of linear probing hashing \\ with full and limited randomness}

\newcommand{\Exp}{\mathbb{E}}
\renewcommand{\Pr}{\mathbb{P}}
\newcommand{\Var}{{\rm Var}}

\newcommand{\ignore}[1]{}
\newcommand{\remove}[1]{}

\hypersetup{colorlinks=true,allcolors=blue}

\newcommand{\EQ}{\;=\;}
\newcommand{\LE}{\;\le\;}
\newcommand{\LT}{\;<\;}
\newcommand{\GE}{\;\ge\;}
\newcommand{\GT}{\;>\;}

\newcommand{\BLD}{\mbox{\sl BLD\/}}
\newcommand{\HIT}{\mbox{\sl HIT}}
\newcommand{\INS}{\mbox{\sl INS\/}}
\newcommand{\MIS}{\mbox{\sl MIS\/}}
\newcommand{\DEL}{\mbox{\sl DEL\/}}

\newcommand{\INSH}{\mbox{\sl INS\/}^{\mathrm{HO}}}
\newcommand{\HITH}{\mbox{\sl HIT\/}^{\mathrm{HO}}}
\newcommand{\BLDH}{\mbox{\sl BLD\/}^{\mathrm{HO}}}
\newcommand{\MISH}{\mbox{\sl MIS\/}^{\mathrm{HO}}}
\newcommand{\SWPH}{\mbox{\sl SWP\/}^{\mathrm{HO}}}
\newcommand{\DELH}{\mbox{\sl DEL\/}^{\mathrm{HO}}}
\newcommand{\HO}{{\mathrm{HO}}}

\newcommand{\avg}{\mathrm{avg}}

\newcommand{\D}{\Delta}
\newcommand{\bD}{\Delta}

\newcommand{\floor}[1]{{\lfloor#1\rfloor}}
\newcommand{\ceil}[1]{{\lceil#1\rceil}}

\usepackage[
    style=alphabetic,
    backend=biber,
    giveninits=false,
    maxbibnames=99,
    maxcitenames=3,
    maxalphanames=4,  minalphanames=3,
    doi=true,
    url=true
]{biblatex}
\AtEveryBibitem{\ifentrytype{misc}{\iffieldundef{eprint}{\iffieldundef{doi}{}{\clearfield{url}\clearfield{urldate}}}{\clearfield{doi}\clearfield{url}\clearfield{urldate}}}{\iffieldundef{doi}{\iffieldundef{eprint}{}{\clearfield{url}\clearfield{urldate}}}{\clearfield{eprint}\clearfield{url}\clearfield{urldate}}}}

\renewbibmacro{in:}{\ifentrytype{article}{}{\printtext{\bibstring{in}\intitlepunct}}}

\DeclareFieldFormat[article,incollection,inproceedings]{title}{\textit{#1}}

\begin{document}

\author{Uri Zwick
\thanks{Blavatnik School of
Computer Science, Tel Aviv University,
  Israel. E-mail: {\tt
    zwick@tau.ac.il}.}}

\date{}
\maketitle

\begin{abstract}

\setlength{\baselineskip}{12pt} \setlength{\parskip}{12pt} \noindent We provide simple analyses of linear probing hashing with full and with limited randomness. Our first result is a short proof of the exact linear probing formulas obtained by Knuth (1962) for the full randomness case. This is done by supplying a simple direct proof of a recurrence relation from which the results follow. Obtaining such a simple direct proof was explicitly mentioned by Knuth (1974) as an open problem. Next, we obtain a simple, {asymptotically tight} analysis of linear probing hashing when the hash function is chosen from a {$5$}-independent family of hash functions. This simplifies previous analyses given by Pagh, Pagh and Ružić (2009), and by Pătraşcu and Thorup ({2015}). Using a coupling argument, we then reduce the analysis of linear probing with almost-uniform hash functions to that with uniform hash functions of the same degree of independence on a smaller table. Finally, we extend our simple full-randomness analysis to an ordered variant of linear probing. The main purpose of this note is expository.
\end{abstract}

\section{Introduction}

Linear probing is one of the most widely used hashing techniques{~\cite{Peterson1957,Knuth1998Book}}. It uses a hash function $h$ to maintain $n$ distinct keys in a table of size~$m$, where naturally $n\le m$. We {let~$\alpha=\frac{n}{m}\le 1$} be the \emph{load factor} of the table.  To insert a new key~$k$ not currently in the table, when $n<m$, compute~$h(k)$ and probe cells $h(k),(h(k)+1)\bmod m,\ldots$ until finding an empty cell. Place~$k$ in this empty cell. To {look up} a key~$k$, follow the same probing sequence until finding~$k$ or an empty cell, or until all $m$ cells have been probed. More details on linear probing and its variants, including the implementation of deletions, are given in Section~\ref{S-linear-probing}.

{Knuth obtained an exact analysis of linear probing in 1962~\cite[p.~536]{Knuth1998Book}, recorded in his 1963 memorandum~\cite{Knuth1963}. Konheim and Weiss published an exact displacement distribution in 1966~\cite[Sections~4--5]{KonheimWeiss1966}; Knuth lists their paper among the first published correct analyses of linear probing~\cite[p.~548]{Knuth1998Book}.} {{Under full randomness and for $\alpha<1$, these exact formulas imply that the expected number}} of probes needed for inserting a new key into a table with load factor $\alpha$, as well as searching for a key not in the table, is at most $\frac{1}{2}\bigl(1+\frac{1}{(1-\alpha)^2}\bigr)$, while the expected number of probes needed for {{searching for a uniformly random key currently in the table}} is at most $\frac{1}{2}\bigl(1+\frac{1}{1-\alpha}\bigr)$.  {{For fixed $0<\alpha<1$, these bounds are attained in the limit as $m\to\infty$ and $n/m\to\alpha$.}}

{Knuth's analysis in Volume~3 of \emph{The Art of Computer Programming} counts occupied runs and simplifies the resulting sums using Abel's identity~\cite[pp.~536--537 and Exercise~27]{Knuth1998Book}.} \footnote{{Knuth also adds the following biographical note in~\cite[p.~536]{Knuth1998Book}:}
\begin{quote}
    ``The author cannot resist inserting a biographical note at this point: I first formulated the following derivation in 1962, shortly after beginning work on The Art of Computer Programming. Since this was the first nontrivial algorithm I had ever analyzed satisfactorily, it had a strong influence on the structure of these books. Ever since that day, the analysis of algorithms has in fact been one of the major themes of my life.''
\end{quote}}
Knuth also discusses the analysis of linear probing in {\cite[p.~334]{Knuth1974}}, {where} he formulates the problem as a {{``modified game of `musical chairs'\thinspace''}}. He notes that the fairly technical analysis of linear probing leads to a surprisingly simple recurrence
\[ \delta(m,n) \EQ \frac{n-1}{2m} + \frac{n-1}{m}\,\delta(m,n-1) \;,\]
where $\delta(m,n)$ is the expected displacement of a uniformly selected random key when~$n$ keys are inserted into a hash table of size~$m$, or equivalently the expected number of chairs skipped past by a randomly selected player when~$n$ players are trying to find empty chairs in a round table of size~$m$. (See Section~\ref{S-linear-probing} for the details.) Knuth then says:

\begin{quote}
    ``If somebody could discover a simple trick by which this simple relation could be proved directly, it would lead to a much more elegant analysis of the hashing algorithm and it might provide further insights. Unfortunately, I have been unable to think of {any} direct way to prove this relation.''
\end{quote}
Our first result is a simple direct proof of the above recurrence, which we call Knuth's recurrence, from which the rest of the analysis of linear probing follows easily.

{Later analyses developed probabilistic and queueing approaches~\cite{MendelsonYechiali1980,Mendelson1982,Mendelson1983}, generating-function methods~\cite{GonnetMunro1984,FlajoletEtAl1998}, and distributional analyses~\cite{Janson2001,Janson2005,Viola2005,JansonViola2016}. A more recent derivation using conditional chain lengths is given by Hentschel, Sirin and Idreos~\cite[Appendix~A.2.2]{HentschelEtAlAppendix}. The proof given here isolates the elementary crossing and key-removal observations needed to derive Knuth's recurrence directly.}

The assumption that the hash function used by linear probing is completely random is mathematically appealing, but extremely unrealistic. Pagh, Pagh and Ru{\v z}i{\'c} \cite{PaghEtAl2009,PaghEtAl2011} analyzed linear probing under the much more realistic assumption that the hash function is chosen from a $t$-independent family of hash functions and showed that $5$-independence is enough to obtain constant expected operation costs {{when the load factor is bounded away from~$1$}}. P{\u a}tra{\c s}cu and Thorup \cite{PatrascuThorup2016} provided an alternative analysis and also showed that $4$-independence on its own is \emph{not} sufficient to ensure constant expected operation costs. P{\u a}tra{\c s}cu and Thorup \cite{PatrascuThorup2012} also showed that some hash families, such as simple tabulation hashing, give constant expected operation costs when used by linear probing even though they are not $5$-independent.

Our second result is a simple analysis of linear probing with a hash function chosen from a uniform $5$-independent family of hash functions. This analysis uses some {of} the ingredients used by our first analysis. We believe that it is simpler and offers some advantages over the previous analyses, as we explain in Sections~\ref{S-limited} and~\ref{S-limited-tight}.

Using a simple coupling argument, we then reduce the analysis of linear probing with almost-uniform hash functions to the analysis with uniform hash functions, but on a slightly smaller table, preserving the degree of independence. The bounds we obtained for uniform $5$-independent families of hash functions thus apply also for almost-uniform $5$-independent families of hash functions without having to modify our analysis.

{Most of the ingredients used in our analyses are known. To the best of our knowledge, their particular combinations in the elementary full- and limited-randomness analyses presented here are new.} The main purpose of this note is expository. The note was written while preparing lectures on hashing for a graduate course on algorithms.

\paragraph{Organization}
The rest of this note is organized as follows. In the next section we describe the linear probing hashing technique and its variants. In Section~\ref{S-deterministic} we describe simple deterministic observations that are central to our simple analyses. In particular, the section defines the standard notion of \emph{crossings} and describes an extremely simple \emph{key removal} lemma (Lemma~\ref{L-removal}) which plays a central role in our full-randomness analysis given in Section~\ref{S-full}. {Section~\ref{S-additional-deterministic} gives additional deterministic properties used in the subsequent analyses.} In Section~\ref{S-limited} we provide a simple analysis of linear probing when used with a hash function chosen randomly from a {uniform~{$5$}-independent} family of hash functions. {In Section~\ref{S-limited-tight} we refine this analysis to obtain asymptotically tight bounds. In Section~\ref{S-almost-uniform} we reduce the analysis with almost-uniform hash functions to that with uniform hash functions on a smaller table.} For simplicity, in these sections and in Section~\ref{S-full} we concentrate on the analysis of insertion and look-up operations. In Section~\ref{S-variants}, we complete the full-randomness analysis of linear probing by considering deletions, and extend the analysis to cover an ordered variant of linear probing, known as \emph{Robin Hood hashing}, defined in Section~\ref{S-linear-probing}. Section~\ref{S-variants} also contains two tables summarizing the exact expected costs of the various operations. We end in Section~\ref{S-concl} with some concluding remarks.

\paragraph{How to read or use this paper}
Although the paper is quite long, a complete analysis of insertions and look-ups in linear probing with full randomness appears in the first 11 pages ({Sections~\ref{S-linear-probing}--\ref{S-full}}). Section~\ref{S-linear-probing} describes the linear probing technique and some {{of}} its ordered variants. An especially short and simple analysis of linear probing with full randomness is obtained by relying on the properties of hash-ordered linear probing, also known as Robin Hood hashing. See the alternative proof of Theorem~\ref{T-recurrence}.
The first analysis of linear probing with hash functions chosen from a uniform $5$-independent family of hash functions requires {{about 6 additional pages}} ({{Sections}}~\ref{S-additional-deterministic} and~\ref{S-limited}). Also noteworthy is Section~\ref{S-almost-uniform} that gives a simple coupling argument that reduces the analysis of linear probing with hash functions chosen from an almost-uniform family of hash functions to the analysis with uniform hash functions on a slightly {{smaller}} table. The description and proof of the reduction require only 2 pages. Finally, Section~\ref{S-variants} discusses deletions as well as the hash-ordered variant of linear probing. It contains tables that summarize all the exact full-randomness results.

\paragraph{AI Disclosure}
Interactions with ChatGPT (Astra 6 and later Astra 6.2) over an extended period of time were used in developing many of the claims and proofs presented in this paper, in drafting and revising the text, and in producing the figures and tables. The author takes full responsibility for the entire content of the paper.

\section{Linear probing and its variants}\label{S-linear-probing}

Linear probing is a simple and elegant open addressing hashing technique. The goal is to maintain a set~$K\subseteq\mathcal{K}$ of~$n$ distinct keys from a universe~$\mathcal{K}$ in a table of size~$m$. We assume of course that $n\le m$. As before, we {let~$0\le \alpha=\frac{n}{m}\le 1$} be the current \emph{load factor}. Each cell of the table can either contain a single key from~$K$ or a special \emph{empty} symbol. (Later we will briefly allow a cell to contain an additional \emph{vacant} symbol.) Initially all cells of the table are empty. The data structure should support \emph{inserting} a new key into the table, \emph{deleting} an existing key from the table, and checking, or \emph{searching}, whether a given key is in the table.

\subsection{Insertions and searches}\label{sub-plain}

The data structure uses a \emph{hash function} $h$ that maps the universe~$\mathcal{K}$ of possible keys into $[m]=\{0,1,\ldots,m-1\}$. To insert a new key $k$ into the table, probe positions $h(k), h(k)+1,\ldots$ in the table and place~$k$ in the first empty cell found. Throughout the paper, the indices $h(k), h(k)+1,\ldots$ are understood to be modulo~$m$. If $n<m$ an empty cell must eventually be found. To search for a key~$k$, follow the same probe sequence $h(k), h(k)+1,\ldots$ until finding a cell containing~$k$, finding an empty cell, or having probed all~$m$ cells. The search is successful if and only if a cell containing~$k$ is found.

The analyses of linear probing under full or limited randomness given in Sections~\ref{S-full} and~\ref{S-limited} use the simple definition given here. In Section~\ref{S-variants}, we extend the full-randomness analysis to cover deletions and also an ordered variant of linear probing. The limited-randomness analysis can also be extended to cover these cases, but to keep this note short, we do not pursue this direction.

\subsection{Deletions}

There are two standard ways to \emph{delete} a key~$k$ from a hash table. Both start by locating~$k$ in the table by probing cells $h(k), h(k)+1,\ldots$. Once found, the first option is to replace~$k$ in the table by a special \emph{vacant} symbol, which indicates that the cell is currently empty but once contained a key. We are not allowed to mark the cell currently containing~$k$ as empty, as this may cause subsequent queries to stop prematurely and fail. Queries need to continue probing past vacant cells. Insertions, on the other hand, may place the key to be inserted in a vacant cell.

Alternatively, we can implement deletions using a \emph{backward-shifting} process. When a key~$k$ is deleted from cell~$i$, probe cells $i+1,i+2,\ldots$ to find {the first key whose probe sequence from its home cell to its current cell passes position~$i$}, if there is one. If such a key~$k'$ is found in cell~$j$, then move~$k'$ to cell~$i$ and repeat the process from cell~$j$, until an empty cell is found. This deletion technique leaves no cells marked as vacant. It also has the nice property that the state of the table after deleting an item is identical to the state of the table if the item was not inserted in the first place. (See Lemma~\ref{L-deletion} below.) When discussing deletions, we assume {that $n<m$ and} that the backward-shifting process is employed.

\subsection{Key-ordered linear probing}

There are two interesting variants of plain linear probing as defined above known as \emph{ordered} linear probing. Both were described by Amble and Knuth {\cite{AmbleKnuth1974}}. These variants impose some limited order on the items residing in the table. A \emph{forward-shifting} process is used during insertions to maintain this limited order, and an appropriate backward-shifting process is used during deletions. Ordered linear probing may speed up look-up operations as described below.

In \emph{key-ordered} linear probing, collisions are resolved in favor of the smaller key, as follows. To insert a new key~$k$ with hash value $h(k)$, probe cells $h(k),h(k)+1,\ldots$ until finding an empty cell, or a cell containing a key $k'>k$. If an empty cell is found, then~$k$ is placed in this cell. If a cell containing a key~$k'>k$ is found, then~$k$ takes the place of~$k'$ and the same process is repeated with~$k'$ starting from the next cell. This insertion rule maintains the invariant that if $k$ is in cell $h(k)+d$ of the table, then cells $h(k),h(k)+1,\ldots,h(k)+d-1$ all contain keys that are smaller than~$k$. Thus a search for~$k$ terminates successfully upon finding~$k$, and unsuccessfully upon finding an empty cell or a key~$k'>k$, or after probing all~$m$ cells without finding~$k$. To delete a key~$k$ currently in the table, use the same backward-shifting process used by unordered linear probing.

A nice property of key-ordered linear probing is that it is \emph{history independent}. The state of the table currently containing a set~$K$ of keys does not depend on the order in which the keys were inserted, and also does not depend on keys that were inserted and then deleted{~\cite{AmbleKnuth1974,JiMa18}}.
\subsection{\texorpdfstring{{Hash-ordered linear probing}}{Hash-ordered linear probing}}

In \emph{hash-ordered} linear probing, also known as \emph{Robin Hood} linear probing {\cite{CelisEtAl1985,Celis1986,PobleteMunroCarlsson1987}}, collisions are resolved in favor of the key further away from its home, with ties broken in favor of the smaller key. More precisely, the \emph{displacement} of a key~$k$ currently residing or probing cell~$i$ is $d(k)=(i-h(k))\bmod m$. To insert a new key~$k$ with hash value $h(k)$, probe cells $h(k),h(k)+1,\ldots$ until finding an empty cell, or a cell containing a key $k'$ with $d(k')<d(k)$ or $d(k')=d(k)$ and $k'>k$. If an empty cell is found, then~$k$ is placed in this cell. If a cell containing a key $k'$ with $d(k')<d(k)$ or $d(k')=d(k)$ and $k'>k$ is found, then $k$ takes the place of~$k'$ and the same process is repeated with~$k'$. Actually, no further comparisons are needed. The suffix of the current run is cyclically shifted one cell to the right, and $k'$ is placed in the freed cell immediately following~$k$. To search for a key, follow the same probing sequence, stopping upon finding the key, an empty cell, or the first cell whose key would have lower priority than the search key, or after probing all~$m$ cells. The backward-shifting process is similar, but it stops at the first empty cell or the first cell containing a key with displacement~$0$.

Hash-ordered linear probing has some advantages over plain linear probing. Like key-ordered linear probing, it is also history independent{~\cite[Section~3]{PobleteMunroCarlsson1987}}. {{Under full randomness and for a fixed load factor $\alpha<1$, it reduces the asymptotic}} {maximum expected cost of unsuccessful searches, over all ranks,} from $\frac{1}{2}\bigl(1+\frac{1}{(1-\alpha)^2}\bigr)$ to $\frac12\bigl(1+\frac1{1-\alpha}\bigr)+\frac{\alpha}{2}$ while keeping the insertion cost essentially unchanged. It also minimizes the \emph{variance} of the {successful-search cost among the linear-probing insertion policies considered here~\cite[Section~3]{PobleteMunroCarlsson1987}; see also~\cite{Janson2005,Viola2005}}.

Hash-ordered linear probing can also provide illuminating alternative proofs of Lemma~\ref{L-displacement} and Theorem~\ref{T-recurrence} below.

We refer to non-ordered linear probing, as described in Section~\ref{sub-plain}, as \emph{plain} linear probing, to distinguish it from the ordered variants considered in this subsection.

\section{Deterministic properties of linear probing}\label{S-deterministic}

Suppose that we are inserting a {set~$K$} of $n$ distinct keys into a table of size~$m$ using plain linear probing with a fixed hash function~$h$. A key~$k$ finds the first empty cell in the table among $h(k),h(k)+1,\ldots$. Suppose, for the time being, that the keys of~$K$ are inserted {into} the table, one by one, using a fixed, but arbitrary order. We later show that most quantities considered in this section do not depend on the order in which the keys of~$K$ are inserted into the table.

The following definitions and observations are fairly standard.

\begin{definition}[Displacements]
    If a key~$k$ is inserted in position $h(k)+d$, as all the cells $h(k),h(k)+1,\ldots,h(k)+d-1$ are occupied, we call~$d=d(k)$ the displacement of~$k$. The number of probes used to insert $k$ into the table is $d(k)+1$. We let
    \[\D=\D(K,h)=\sum_{k\in K} d(k)\] be the \emph{total} displacement of all the keys in~$K$.
\end{definition}

\begin{definition}[Crossings]
    A key~$k$ inserted in position $h(k)+d$ is said to \emph{cross} the boundaries between cells $h(k)+j-1$ and $h(k)+j$, for $j=1,2,\ldots,d$. We {let~$c_i=c_i(K,h)$} be the number of keys that cross the boundary between position $i-1$ and~$i$.
\end{definition}

{These crossing numbers are Knuth's \emph{carry sequence}, with the probing direction reversed~\cite[p.~538, equations~(44)--(45)]{Knuth1998Book}.} They also correspond to \emph{overflow} variables in previous analyses.
\begin{fact}
    $\D = \sum_{i=0}^{m-1} c_i$.
\end{fact}

\begin{proof}
    A key with displacement~$d$ crosses exactly $d$ boundaries.
\end{proof}

{The insertion-order invariance of the total displacement, with an adjacent-transposition proof, goes back to Peterson~\cite[p.~137]{Peterson1957}. The same argument also applies to the identity of the occupied cells and to the individual crossing numbers.}

\begin{lemma}[Order invariance]\label{L-order}
    {{Suppose that each insertion starts at the new key's home cell and proceeds through consecutive cells to the first empty cell. At an occupied cell, either the probing key or the resident key may stay, while the other continues to the next cell. Then the occupied cells, the crossing numbers $c_i=c_i(K,h)$, for $0\le i<m$, and the total displacement~$\D=\D(K,h)$ do not depend on the insertion order or on the choices made at collisions.}}
\end{lemma}

\begin{proof}
    An insertion starting at $h(k)$ probes consecutive cells until reaching the first empty cell. It adds this cell to the set of occupied cells and adds one crossing to every boundary traversed. This remains true if swaps are performed along the way: a swap merely changes the identity of the key that continues probing. Thus, for any fixed insertion order, the occupied cells and the crossing numbers, and hence the total displacement, do not depend on the insertion policy.

    It remains to show that interchanging two consecutive insertions does not change the occupied cells or the crossing numbers. Consider the insertion of two keys $k_1$ and $k_2$, and {let~$i_1$} and $i_2$ be the first empty cells starting at $h(k_1)$ and $h(k_2)$, respectively, before either insertion. If $i_1\ne i_2$, the two probe sequences are disjoint, so the order of the two insertions does not matter. If $i_1=i_2$, the first insertion fills this cell and the second continues past it to the next empty cell. In either order, the same two empty cells are filled, and the boundaries crossed, counted with multiplicity, are those on the two original probe sequences together with those on the common extension to the next empty cell. The claim follows.
\end{proof}

\begin{definition}[Arrivals]
    {Let~$a_i=|\{k\in K \mid h(k)=i\}|$} be the number of keys mapped by the hash function~$h$ into cell~$i$. More generally, if~$I$ is an interval, {let~$A(I)=|\{k\in K \mid h(k)\in I\}|$}.
\end{definition}

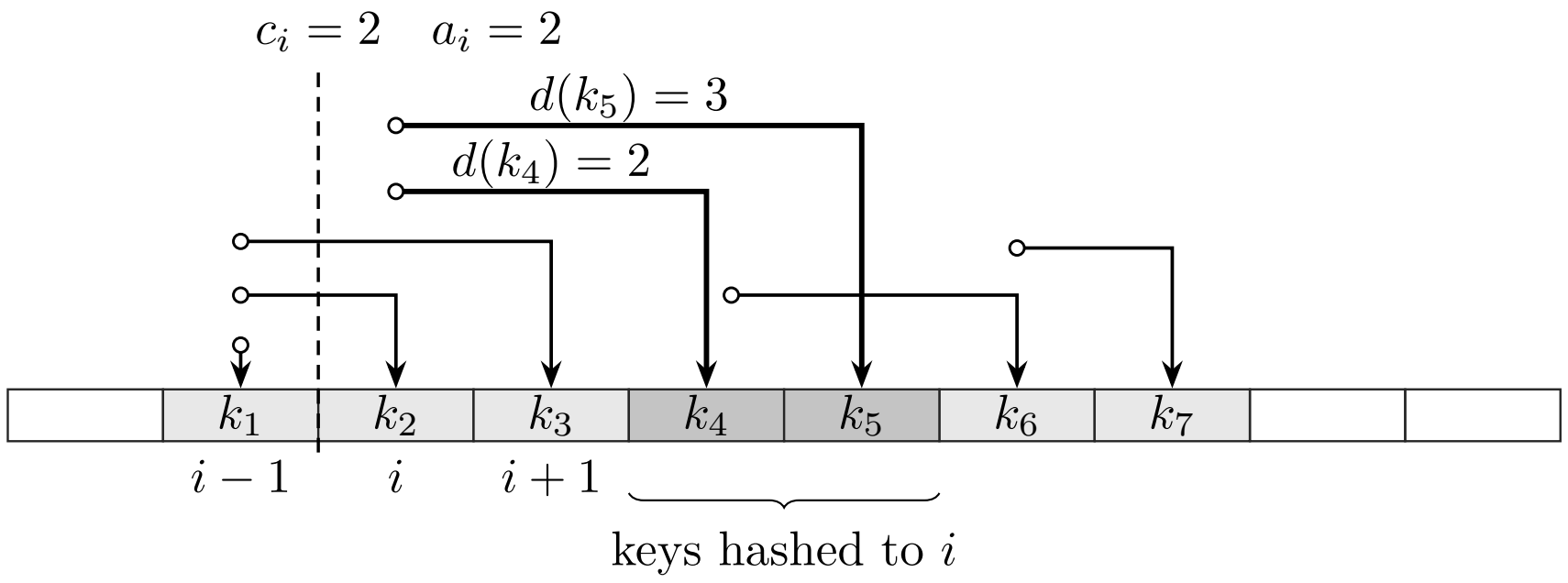
\begin{figure}[t]
\centering
\begin{tikzpicture}[x=1.12cm,y=.68cm,font=\small]
  \lpcell{0}{0}{}
  \foreach \j in {1,2,3,6,7}{\lpcell[lp occupied]{\j}{0}{$k_{\j}$}}
  \foreach \j in {4,5}{\lpcell[lp highlighted]{\j}{0}{$k_{\j}$}}
  \foreach \j in {8,9}{\lpcell{\j}{0}{}}
  \draw[lp boundary] (2,-.12) -- (2,3.94);
  \node[above] at (2,3.94) {$c_i=2$};
  \foreach \home/\dest/\lpheight in {1/1/1.02,1/2/1.55,1/3/2.12,6/7/2.05}{
    \draw[lp arrow] ({\home+.5},\lpheight) -- ({\dest+.5},\lpheight) -- ({\dest+.5},.56);
    \node[lp home] at ({\home+.5},\lpheight) {};
  }
  \draw[lp arrow] (4.66,1.55) -- (6.5,1.55) -- (6.5,.56);
  \node[lp home] at (4.66,1.55) {};
  \foreach \dest/\lpheight in {4/2.65,5/3.35}{
    \draw[lp arrow,line width=1.1pt] (2.5,\lpheight) -- ({\dest+.5},\lpheight) -- ({\dest+.5},.56);
    \node[lp home] at (2.5,\lpheight) {};
  }
  \node[above,inner sep=2pt,yshift=-1.5pt,text=black] at (3.5,2.65) {$d(k_4)=2$};
  \node[above,inner sep=2pt,yshift=-1.5pt,text=black] at (4,3.35) {$d(k_5)=3$};
  \node[above] at (3.15,3.94) {$a_i=2$};
  \node[below] at (1.5,0) {$i-1$};
  \node[below] at (2.5,0) {$i$};
  \node[below] at (3.5,0) {$i+1$};
  \draw[lp brace,decoration={brace,mirror,amplitude=3pt}] (4,-.55) -- (6,-.55)
       node[midway,below=4pt] {keys hashed to $i$};
\end{tikzpicture}
\vspace{7pt}
\caption{Arrivals, crossings and displacements in a table obtained by hash-ordered linear probing. A circle marks the home cell of a key and the arrow points to the cell containing the key. Two keys cross the boundary into cell~$i$, and two keys are hashed to~$i$. The latter have displacements $c_i$ and $c_i+1$.}
\label{fig-arrivals-crossings}
\end{figure}

Figure~\ref{fig-arrivals-crossings} illustrates the notions of arrivals, crossings and displacements.

{For every real number~$x$, {let~$x^+=\max\{0,x\}$}.}

\begin{fact}\label{F-ci}
    $c_{i+1}=(c_i+a_i-1)^+$.
\end{fact}

\begin{proof}
    Exactly $c_i+a_i$ keys probe cell~$i$. If $c_i+a_i>0$, then one of these items stays in cell~$i$ and the rest cross the boundary to cell $i+1$. If $c_i+a_i=0$ then also $c_{i+1}=0$ as no key can cross the boundary between cell~$i$ and~$i+1$.
\end{proof}

\begin{lemma}[Total displacement identity]\label{L-displacement}
    \[ \D \EQ \sum_{i=0}^{m-1} a_ic_i + \sum_{i=0}^{m-1}\binom{a_i}{2} \EQ \sum_{k\in K} c_{h(k)} + \sum_{i=0}^{m-1}\binom{a_i}{2} \;.\]
\end{lemma}

\begin{proof}
    By Fact~\ref{F-ci}, for every $0\le i<m$ we have $c_{i+1}=(c_i+a_i-1)^+$. It follows that $\binom{c_{i+1}+1}{2}=\binom{c_i+a_i}{2}$. Indeed, if $c_i+a_i\ge 1$, then $c_{i+1}=a_i+c_i-1$ and the relation {holds}. If $c_i+a_i=0$, then $c_{i+1}=0$ and the relation also holds as $\binom{1}{2}=\binom{0}{2}=0$. Thus, we have:
    \[ \binom{c_{i+1}}{2} + c_{i+1} \EQ \binom{c_{i+1}+1}{2} \EQ \binom{c_i+a_i}{2} \EQ \binom{c_i}{2} + c_ia_i + \binom{a_i}{2} \;. \]
    When we sum this equality for every~$i$, the terms $\sum_{i=0}^{m-1}\binom{c_{i+1}}{2}$ and $\sum_{i=0}^{m-1}\binom{c_{i}}{2}$ cancel out and thus:
    \[ \D \EQ \sum_{i=0}^{m-1} c_{i+1} \EQ \sum_{i=0}^{m-1} a_ic_i + \sum_{i=0}^{m-1} \binom{a_i}{2} \;.\]
    Finally, note that $\sum_{i=0}^{m-1} a_ic_i=\sum_{k\in K} c_{h(k)}$.
\end{proof}

An alternative proof of Lemma~\ref{L-displacement} can be obtained by considering hash-ordered linear probing. {It uses the consecutive displacements of keys with the same home cell; see~\cite[Lemma~2.1]{Janson2005} and~\cite[Section~10]{JansonViola2016}.}

\begin{proof}[Alternative proof of Lemma~\ref{L-displacement}]
    By Lemma~\ref{L-order}, the total displacement $\D$ does not depend on the variant used to insert the $n$ keys into the table. Assume, therefore, that hash-ordered insertion is used. When hash-ordered insertion is used, the $c_i$ keys that cross into~$i$ have priority over the $a_i$ keys hashed into~$i$, but these $a_i$ keys have priority over all keys hashed to $i+1$, $i+2$, \dots. The situation is illustrated in Figure~\ref{fig-arrivals-crossings}. The $a_i$ keys hashed to~$i$ are thus placed in cells $i+c_i, i+c_i+1,\ldots,i+c_i+a_i-1$, in some order that depends on their keys, and have displacements $c_i,c_i+1,\ldots,c_i+a_i-1$. The total displacement of these $a_i$ keys is thus
    \[ \sum_{j=0}^{a_i-1}(c_i+j) \EQ c_ia_i + \frac{a_i(a_i-1)}{2} \EQ c_ia_i + \binom{a_i}{2} \;.\]
    Summing over all values of~$i$ we get the claim of the lemma.
\end{proof}

The alternative proof of Lemma~\ref{L-displacement} is simpler and more intuitive, but it requires the description of hash-ordered linear probing and a proof of Lemma~\ref{L-order}.

{The following key-removal observation appears in the analysis of Robin Hood linear probing by Poblete, Munro and Carlsson~\cite[Section~5]{PobleteMunroCarlsson1987}; see also Janson and Viola~\cite[Section~10]{JansonViola2016}.}

\begin{figure}[t]
\centering
\begin{tikzpicture}[x=1.12cm,y=.68cm,font=\small]
  \foreach \y in {4.45,0}{
    \lpcell{0}{\y}{}
    \foreach \j in {1,...,7}{\lpcell[lp occupied]{\j}{\y}{$k_{\j}$}}
    \lpcell{9}{\y}{}
    \draw[lp boundary] (2,{\y-.12}) -- (2,{\y+1.78});
    \foreach \dest/\lpheight in {2/1.05,3/1.55}{
      \draw[lp arrow] (1.5,{\y+\lpheight}) -- ({\dest+.5},{\y+\lpheight}) -- ({\dest+.5},{\y+.56});
      \node[lp home] at (1.5,{\y+\lpheight}) {};
    }
    \node[below] at (2.5,\y) {$h(k)$};
  }
  \lpcell{8}{4.45}{}
  \lpcell[lp highlighted]{8}{0}{$k$}
  \node[anchor=west] at (0,6.55) {Before inserting $k$};
  \node[anchor=west] at (0,2.85) {After inserting $k$};
  \node[anchor=west] at (3.75,5.97) {$c_{h(k)}^{(-k)}=2$};
  \node[anchor=west] at (3.75,1.33) {$c_{h(k)}=2$};
  \draw[lp arrow,line width=1.1pt] (2.5,2.05) -- (8.5,2.05) -- (8.5,.56);
  \node[lp home] at (2.5,2.05) {};
  \node[above,inner sep=2pt] at (6.5,2.05) {last insertion};
\end{tikzpicture}
\vspace{7pt}
\caption{The key removal lemma (Lemma~\ref{L-removal}). Insert $k$ last, starting at $h(k)$. Its probe sequence reaches the first empty cell without crossing the boundary immediately preceding $h(k)$. Only the paths relevant to the lemma are shown.}
\label{fig-key-removal}
\end{figure}
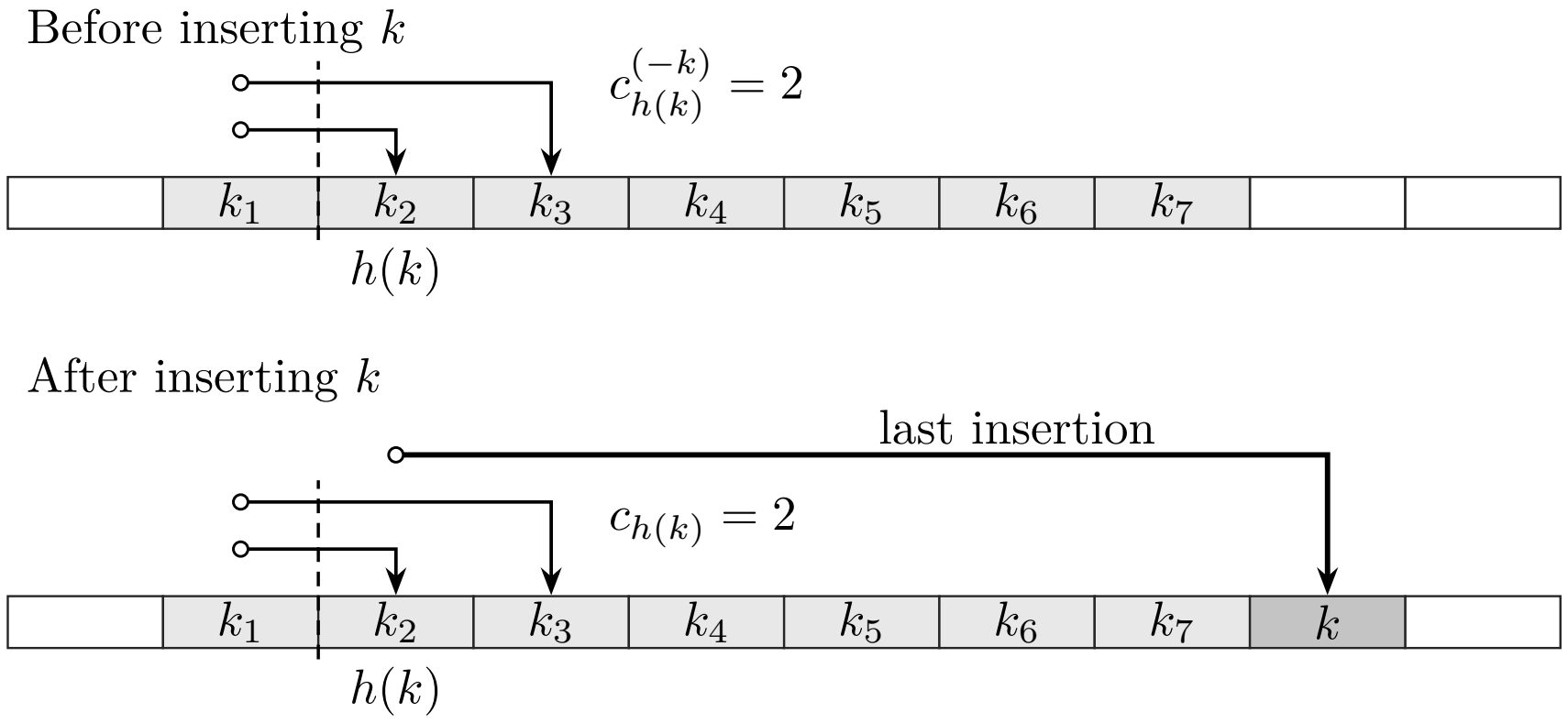

\begin{lemma}[Key removal]\label{L-removal}
    For every hash function~$h$, every set of keys $K$ with $|K|\le m$, and every $k\in K$, we have
    \[ c_{h(k)}(K,h) \EQ c_{h(k)}(K\setminus\{k\},h) \;.\]
\end{lemma}
\begin{proof}
    By Lemma~\ref{L-order}, we may assume that $k$ is inserted last. When~$k$ is inserted, there is at least one empty cell in the table, and $k$ finds such a cell without crossing the boundary from $h(k)-1$ to~$h(k)$. Thus, the insertion of~$k$ does not change the number of crossings into $h(k)$ (see Figure~\ref{fig-key-removal}).
\end{proof}

{Further deterministic properties of crossings and occupied runs are given in Section~\ref{S-additional-deterministic}.}

\section{Linear probing with full randomness}\label{S-full}

{Let~$\D=\D(K,h)$} be the total displacement when inserting a set~$K$ of~$n$ distinct keys into a hash table {of} size~$m$ when a hash function~$h$ is used. When the hash function~$h$ is random, $\D$ is a random variable. We {let~$\D_n=\Exp_h[\D(K,h)]$} when $|K|=n$ and when a completely random hash function~$h$ is used. Since~$h$ is random, the expectation depends only on the size $n=|K|$, and on the size~$m$ of the table which we assume to be fixed.

Our main result is a direct proof of Knuth's recurrence for $\D_n$. (Note that in the notation of Knuth \cite{Knuth1974}, $\delta(m,n)=\frac{\D_n}{n}$.)

\begin{theorem}[Knuth's recurrence]\label{T-recurrence}
    For $1\le n\le m$,
    \[ \D_0\EQ \bD_1\EQ 0 \quad,\quad \D_n \EQ \frac{n}{m} \D_{n-1} + \frac{\binom{n}{2}}{m} \;. \]
\end{theorem}

\begin{proof}
    By Lemma~\ref{L-displacement} we have
    \[ \D \EQ \sum_{k\in K} c_{h(k)} + \sum_{i=0}^{m-1}\binom{a_i}{2} \;.\]
    Taking expectations we have
    \[ \bD_n \EQ \sum_{k\in K} \Exp[c_{h(k)}] + \Exp\left[\sum_{i=0}^{m-1}\binom{a_i}{2}\right] \EQ \sum_{k\in K} \Exp[c_{h(k)}] + \frac{\binom{n}{2}}{m} \;.\]
    Note that $\Exp\left[\sum_{i=0}^{m-1}\binom{a_i}{2}\right]$ is the expected number of collisions which is equal to $\frac{\binom{n}{2}}{m}$, as {{each of the~$\binom{n}{2}$ pairs of keys collides}} with probability $\frac1m$.

    {Let~$k\in K$} be an arbitrary key.
    Let $c_{h(k)}=c_{h(k)}(K,h)$ and $c_{h(k)}^{(-k)}=c_{h(k)}(K\setminus\{k\},h)$.
    By Lemma~\ref{L-removal}, we have $c_{h(k)}=c_{h(k)}^{(-k)}$. Choose the random hash values of all keys in two stages. First choose a random hash value $h(k')$ for every $k'\ne k$. These hash values uniquely determine $c_i^{(-k)}$ for every $i=0,1,\ldots,m-1$. Next choose $h(k)$. As $h(k)$ is uniform and independent of all other hash values, and has no influence on $c_i^{(-k)}$, we have:
    \[ \Exp[ c_{h(k)}] \EQ \Exp[ c_{h(k)}^{(-k)}] \EQ \frac{1}{m}\sum_{i=0}^{m-1}\Exp\left[c_i^{(-k)}\right] \EQ \frac{\bD_{n-1}}{m} \;.\]
    As this holds for every $k\in K$, we have
    \[ \bD_n \EQ \sum_{k\in K} \Exp[c_{h(k)}] + \frac{\binom{n}{2}}{m} \EQ \frac{n}{m}\bD_{n-1} + \frac{\binom{n}{2}}{m} \;. \qedhere\]
\end{proof}

If $i$ is a uniformly random cell in the table, chosen independently of~$h$, then $\Exp_{h,i}[c_i]=\frac{\Delta_n}{m}$. Similarly, if~$k$ is chosen uniformly from $K$, independently of~$h$, then $\Exp_{h,k}[d(k)]=\frac{\Delta_n}{n}$. However, for a fixed key $k\in K$, the uniformity of~$h(k)$ does not imply that $\Exp_h[c_{h(k)}]=\frac{\Delta_n}{m}$, since~$h(k)$ need not be independent of the crossing numbers. Indeed, the proof of Theorem~\ref{T-recurrence}, using the key removal lemma, shows that $\Exp_h[c_{h(k)}]=\frac{\Delta_{n-1}}{m}$.

Treating the arrivals~$a_i$ and incoming crossings~$c_i$ as independent would imply $\Exp_h[c_{h(k)}]=\frac{\Delta_n}{m}$ for every fixed key~$k\in K$, yielding the Schay--Spruth approximation discussed by Knuth~\cite[pp.~538--539, equations~(46)--(51)]{Knuth1998Book}.

Using hash-ordered linear probing we can obtain an alternative proof of Knuth's recurrence (Theorem~\ref{T-recurrence}) that uses the key removal lemma (Lemma~\ref{L-removal}), but not the total displacement identity (Lemma~\ref{L-displacement}). {{This gives a particularly short proof of the recurrence for the total displacement, which is shared by plain and hash-ordered linear probing.}}

\begin{proof}[Alternative proof of Theorem~\ref{T-recurrence}]
    Use hash-ordered linear probing. This may change the individual
    displacements of the keys, but by Lemma~\ref{L-order} it preserves
    their total displacement $\Delta=\sum_{k\in K}d(k)$.
    Thus, for a uniformly random key $k\in K$, chosen independently
    of~$h$, we still have $\Exp[d(k)]=\frac{\D_n}{n}$, as noted above.

    For any key~$k\in K$, the keys preceding~$k$ on its probe sequence
    in the final table are precisely the~$c_{h(k)}$ keys that cross
    into cell~$h(k)$ and the keys smaller than~$k$ that also hash
    to~$h(k)$. By the key removal lemma (Lemma~\ref{L-removal}) we have
    $c_{h(k)}=c^{(-k)}_{h(k)}$, and thus
    \[
        d(k) \EQ c_{h(k)}^{(-k)}
        + |\{k'\in K\mid k'<k\ ,\ h(k')=h(k)\}|\;.
    \]
    As in the first proof, for every fixed key~$k$ we have
    $\Exp_h[c_{h(k)}^{(-k)}]=\frac{\D_{n-1}}{m}$.
    A uniformly random key has $\frac{n-1}{2}$ smaller keys on
    average, and each such key collides with it with probability
    $\frac1m$. Taking expectations over~$k$ and~$h$, we therefore get
    \[
        \frac{\D_n}{n} \EQ \Exp[d(k)]
        \EQ \frac{\D_{n-1}}{m}+\frac{n-1}{2m}\;,
    \]
    which is Knuth's recurrence.
\end{proof}

\begin{notation}
    {Let~$n^{\underline{j}}=n(n-1)\dots(n-j+1)$} and $n^{\underline{0}}=1$.
\end{notation}

\begin{definition}[Knuth {\cite[p.~537, equation~(42)]{Knuth1998Book}}]
    For every $m\ge 1$ and $0\le n\le m$, let
    \[ Q_0(m,n) \EQ \sum_{j=0}^n \frac{n^{\underline{j}}}{m^j} \quad,\quad Q_1(m,n) \EQ \sum_{j=0}^n (j+1)\frac{n^{\underline{j}}}{m^j} \;.\]
\end{definition}

{The following bounds are the upper estimates in Knuth's equation~(43)~\cite[p.~537]{Knuth1998Book}.}

\begin{lemma}\label{L-Q12}
    For every $0\le \alpha=\frac{n}m<1$ we have
    \[ Q_0(m,n) \LE \frac{1}{1-\alpha} \quad,\quad Q_1(m,n) \LE \frac{1}{(1-\alpha)^2} \;.\]
\end{lemma}

\begin{proof}
    Since $n^{\underline{j}} \le n^j$, we have
    \begingroup
    \[ Q_0(m,n) \LE \sum_{j=0}^\infty \alpha^j \EQ \frac1{1-\alpha}
    \quad,\quad Q_1(m,n) \LE \sum_{j=0}^\infty (j+1)\alpha^j \EQ \frac1{(1-\alpha)^2} \;. \qedhere\]
    \endgroup
\end{proof}

\begin{corollary}
    For $1\le n\le m$,
    \[\bD_n \EQ \frac{1}{2} \sum_{j=1}^{n-1} \frac{n^{\underline{j+1}}}{m^j} \EQ n\,\frac{Q_0(m,n-1)-1}{2} \;.\]
\end{corollary}

\begin{proof}
    We prove the first equality by induction on~$n$. {The claim holds for $n=1$. For $n\ge2$, the recurrence relation and the induction hypothesis give}
    \begingroup
    \[ \D_n \EQ \frac{n}{m}\D_{n-1}+\frac{\binom n2}{m}
        \EQ \frac12\sum_{j=1}^{n-2}\frac{n^{\underline{j+2}}}{m^{j+1}}+\frac{n^{\underline2}}{2m}
        \EQ \frac12\sum_{j=1}^{n-1}\frac{n^{\underline{j+1}}}{m^j}\;. \]
    \endgroup
    The second equality follows from the definition of $Q_0(m,n-1)$.
\end{proof}

\begin{definition}[Cost of insertions and successful and unsuccessful searches]\label{D-cost}
\mbox{}
\begin{itemize}
    \item {Let~$\INS_{m,n}$} be the expected number of probes needed to insert the $(n+1)$-st key into a hash table of size~$m$ that already contains $n$ keys.
    \item {Let~$\BLD_{m,n}$} be the total expected number of probes needed to insert $n$ keys into an initially empty table of size~$m$.
    \item {Let~$\HIT_{m,n}(\avg)$} be the expected number of probes performed while searching for a {{uniformly}} random key currently in the table, when the table is of size~$m$ and contains $n$ keys.
    \item  {Let~$\MIS_{m,n}$} be the expected number of probes performed while searching for a key not contained in the table, when the table is of size~$m$ and contains $n$ keys.
\end{itemize}

\end{definition}

We use the suffix $(\avg)$ for the average of the expected costs and $(\max)$ for the maximum of the expected costs (not the expected maximum cost). Under full randomness, a cost that does not depend on the choice of the operation key needs no such suffix. Unless otherwise stated, the costs refer to plain linear probing. A superscript~$\HO$ will be used in Section~\ref{S-variants} to denote the corresponding costs for hash-ordered linear probing.

Note that with a completely random hash function, independent of the keys currently in the table and the key to be inserted, $\INS_{m,n}$ does indeed depend only on~$m$ and~$n$, and not on the keys currently in the table and the key to be inserted. Similar observations hold for the other expectations appearing in Definition~\ref{D-cost}.

{We can now recover the classical exact formulas~\cite[Theorem~K, p.~537]{Knuth1998Book}.}

\begin{theorem}\label{T-full}
    With a completely random hash function~$h$ we have:
    \[ \BLD_{m,n} \EQ n\,\HIT_{m,n}(\avg) \EQ n\,\frac{1+Q_0(m,n-1)}{2}  \LE \frac{n}{2}\left(1+\frac{1}{1-\alpha}\right) \quad,\quad 1\le n\le m \;,\]
    \[ \HIT_{m,n}(\avg) \EQ \frac{\BLD_{m,n}}{n} \EQ \frac{1+Q_0(m,n-1)}{2}  \LE \frac{1}{2}\left(1+\frac{1}{1-\alpha}\right) \quad,\quad 1\le n\le m \;,\]
    \[ \INS_{m,n}\EQ \MIS_{m,n} \EQ \frac{1+Q_1(m,n)}{2} \LE \frac{1}{2}\left(1+\frac{1}{(1-\alpha)^2}\right)\quad,\quad 0\le n<m \;.\]
    The inequalities hold only when $n<m$, so $\alpha=\frac{n}m<1$.
\end{theorem}

\begin{proof}
    The expected total number of probes needed to insert $n$ keys into a table of size~$m$ is
    \[ \BLD_{m,n} \EQ  n + \D_n \EQ n + n\,\frac{Q_0(m,n-1)-1}{2} \EQ n\, \frac{1+Q_0(m,n-1)}{2} \;.\]
    In the basic, non-ordered, version of linear probing inserted keys are not moved by subsequent insertions. Hence the number of probes needed to find a key in the table is equal to the number of probes made when the key was inserted. Hence,
    \[ \HIT_{m,n}(\avg) \EQ \frac{\BLD_{m,n}}{n} \EQ \frac{1+Q_0(m,n-1)}{2} \;.\]
    Next note that $\BLD_{m,n} = \sum_{j=0}^{n-1} \INS_{m,j}$, and hence
    \begin{align*}
     \INS_{m,n} & \EQ \BLD_{m,n+1} - \BLD_{m,n} \EQ 1 + \D_{n+1}-\D_n \\
&\EQ 1+\frac12\sum_{j=1}^{n}
\frac{(n+1)^{\underline{j+1}}-n^{\underline{j+1}}}{m^j}
\EQ 1+\frac12\sum_{j=1}^{n}
(j+1)\frac{n^{\underline j}}{m^j} \EQ \frac{1+Q_1(m,n)}2 \;.
    \end{align*}
    Finally, the number of probes in an unsuccessful search for a given key is equal to the number of probes needed to insert the key into the table. Hence $\MIS_{m,n}=\INS_{m,n}$.
\end{proof}

\begingroup
{The classical full-randomness search formulas~\cite{Knuth1998Book} also give exact expectations for crossings and occupied runs.} Here $\ell_i$ denotes the number of consecutive occupied cells starting at cell~$i$, with $\ell_i=0$ if cell~$i$ is empty (see Definition~\ref{D-occupied-runs}).

\begin{corollary}[Crossings and occupied runs]\label{C-full-crossings-runs}
    If~$h$ is completely random, then for every $0\le i<m$,
    \[ \Exp[c_i]\EQ\frac12\sum_{r=2}^{n}\frac{n^{\underline r}}{m^r}\EQ\frac{Q_0(m,n)-1-\alpha}{2} \LE\frac{\alpha^2}{2(1-\alpha)}\;,\qquad 0\le n\le m\;,\]
    \[ \Exp[\ell_i]\EQ\frac12\sum_{r=1}^{n}(r+1)\frac{n^{\underline r}}{m^r}\EQ\frac{Q_1(m,n)-1}{2} \LE\frac{\alpha(2-\alpha)}{2(1-\alpha)^2}\;,\qquad 0\le n<m\;.\]
    {{Here}} empty sums are interpreted as~$0$. The first inequality assumes $n<m$. If $n=m$, then $\ell_i=m$.
\end{corollary}

\begin{proof}
    Since $\D=\sum_i c_i$, rotation symmetry gives $\Exp[c_i]=\D_n/m$. For $n<m$, inserting a new key with an independent uniform hash value incurs expected displacement $\Exp[\ell_i]$. Thus,
    \[ \Exp[\ell_i]\EQ\INS_{m,n}-1\EQ\D_{n+1}-\D_n\;.\]
    Substituting the expressions for $\D_n$ and $\INS_{m,n}$ proves the exact formulas. The upper bounds follow, as in Lemma~\ref{L-Q12}, by using $n^{\underline r}\le n^r$ and extending both sums to infinity.
\end{proof}

For a fixed $0<\alpha<1$, both upper bounds are attained in the limit as $n,m\to\infty$ with $n/m\to\alpha$, by termwise convergence and geometric domination.
\endgroup

\section{\texorpdfstring{{Additional deterministic properties of linear probing}}{Additional deterministic properties of linear probing}}\label{S-additional-deterministic}\label{sub-combinatorial}

\begingroup
We now establish additional deterministic properties of linear probing that will be used in the analyses with limited independence {in Sections~\ref{S-limited} and~\ref{S-limited-tight}}, and in the reduction from almost-uniform hash functions to uniform hash functions of Section~\ref{S-almost-uniform}. We present these properties separately from Section~\ref{S-deterministic} because they are not needed for the analysis under full randomness in Section~\ref{S-full}. Throughout this section, $K$ is any fixed set of $n\le m$ distinct keys and $h$ is any fixed hash function.

For every cell~$i$ and every integer $0\le r\le m$, let
\[ A_r^-(i)\EQ A([i-r,i)) \quad,\quad A_r^+(i)\EQ A([i,i+r))\;.\]
These are the total number of arrivals to the interval of length~$r$ that ends just before~$i$, and to the interval of length~$r$ that starts at~$i$. Throughout the paper, $[i-r,i)$ and $[i,i+r)$ denote cyclic intervals. For example, {if} $i<r$, then $[i-r,i)=[0,i)\cup [m-r+i,m)$.

\begingroup
\begin{definition}[Lengths of occupied runs]\label{D-occupied-runs}
    For every $0\le i<m$, {let~$\ell_i$} be the number of consecutive occupied cells starting at cell~$i$, with cell indices interpreted modulo~$m$. Thus, $\ell_i=0$ if cell~$i$ is empty. If the table is full, {let~$\ell_i=m$}.
\end{definition}
\endgroup

{The following maximum-surplus expression is the standard representation of the overflow in the queue associated with linear probing; see Janson and Viola~\cite[Section~7]{JansonViola2016}.}

\begin{lemma}[Maximum interval surplus]\label{L-ci}
    For every $0\le i<m$,
    \[ c_i \EQ \max_{0\le r<m} (A([i-r,i))-r)\;.\]
     The maximum above allows $r=0$ to cover the case $c_i=0$.
\end{lemma}

\begin{proof}
    Reasoning as in the proof of Fact~\ref{F-ci}, we get that $c_i \ge A([i-r,i))-r$, for every $0\le r<m$. Indeed, $A([i-r,i))$ keys are mapped into the interval $[i-r,i)$ and at most~$r$ keys can stay there. Thus, $c_i \ge \max_{0\le r<m} (A([i-r,i))-r)$. To prove equality, {let~$r$} be the smallest index such that $i-r-1$ is unoccupied, if $n<m$, or filled by {the} last insertion, if $n=m$. In both cases $c_{i-r}=0$. Since all positions in $[i-r,i)$ are occupied, we have $c_i=A([i-r,i))-r$.
\end{proof}

\begingroup
\begin{lemma}[Occupied runs]\label{L-l-characterization}
    For every $0\le i<m$,
    \[ \ell_i\EQ\max\{0\le s\le n\mid c_i+A_r^+(i)\ge r\text{ for every }1\le r\le s\}\;,\]
    where $r$ and $s$ are integers. The condition for $s=0$ is vacuous.
\end{lemma}

\begin{proof}
    If $s\le\ell_i$, then for every $1\le r\le s$ all the cells in $[i,i+r)$ are occupied. Each key occupying such a cell either hashes into this interval or crosses its initial boundary, so $c_i+A_r^+(i)\ge r$. Conversely, if $s>\ell_i$, {let~$r=\ell_i+1\le s$}. The interval $[i,i+r)$ consists of $r-1$ occupied cells followed by an empty cell. No key crosses that empty cell, so $c_i+A_r^+(i)=r-1<r$. This proves the claim.
\end{proof}
\endgroup

{Let~$[P]$} denote the indicator of a proposition~$P$, i.e., $[P]=1$, if $P$ holds, and $[P]=0$, otherwise.

\begin{lemma}\label{L-c-count}
    {For every $0\le i<m$,}
    \[ c_i \LE \sum_{r=1}^{m-1}[A_r^-(i)>r]\;.\]
\end{lemma}

\begin{proof}
    If $c_i=0$ there is nothing to prove. Assume, therefore, that $c_i>0$. By Lemma~\ref{L-ci}, there is an $\ell\ge 1$ such that $A_\ell^-(i)-\ell=c_i$. As $\ell+c_i=A_\ell^-(i)\le n\le m$, for every $\ell\le r<\ell+c_i$ we have
    \[ A_r^-(i) \GE A_\ell^-(i) \EQ \ell+c_i \GT r\;.\]
    There are exactly~$c_i$ such values of~$r$. See Figure~\ref{fig-combinatorial}(a).
\end{proof}

\begin{lemma}\label{L-l-count}
    {If $n<m$, then for every $0\le i<m$ and every $0\le\beta<1$,}
    \[ \ell_i \LE \frac{c_i}{1-\beta}+\sum_{r=1}^{m-1}[A_r^+(i)>\beta r]\;.\]
\end{lemma}

\begin{proof}
    {By Lemma~\ref{L-l-characterization}, $c_i+A_r^+(i)\ge r$ for every $1\le r\le\ell_i$.} If $A_r^+(i)\le\beta r$, then $c_i\ge(1-\beta)r$, or equivalently $r\le\frac{c_i}{1-\beta}$. Thus, among the~$\ell_i$ values $1\le r\le\ell_i$, at most $\frac{c_i}{1-\beta}$ satisfy $A_r^+(i)\le\beta r$, and every other value contributes to the sum on the right-hand side of the inequality. See Figure~\ref{fig-combinatorial}(b).
\end{proof}

\begin{figure}[t]
\centering
\begingroup
\tikzset{lp table/.append style={draw=black!85},lp occupied/.append style={fill=black!9}}
\begin{tikzpicture}[x=1.05cm,y=.62cm,font=\small,color=black]
  \foreach \j/\a/\lab in {0/0/{i-5},1/0/{i-4},2/0/{i-3},3/2/{i-2},4/3/{i-1},5/2/{i}}{
    \lpcell{\j}{0}{$\a$}
    \node[below] at ({\j+.5},0) {$\lab$};
  }
  \draw[lp boundary] (5,-.55) -- (5,3.55);
  \node[anchor=west] at (6.45,.275) {arrivals $a_j$};
  \draw[lp brace,line width=.7pt] (3,.85) -- (5,.85) node[midway,above=2pt] {$\ell=2$};
  \draw[lp brace] (2,1.85) -- (5,1.85) node[midway,above=2pt] {$r=3$};
  \draw[lp brace] (1,2.85) -- (5,2.85) node[midway,above=2pt] {$r=4$};
  \node[anchor=west,align=left] at (6.45,2.25) {$A^-_2(i)=5$, $c_i=3$\\[2pt]
     $A^-_r(i)>r$ for $r=2,3,4$};
\end{tikzpicture}
\par\smallskip
{\small\bfseries (a) Backward intervals\par}
\vspace{12pt}
\begin{tikzpicture}[x=1.05cm,y=.62cm,font=\small,color=black]
  \lpcell[lp occupied]{0}{0}{}
  \foreach \j in {1,...,7}{\lpcell[lp occupied]{\j}{0}{}}
  \lpcell{8}{0}{}
  \foreach \j/\a in {1/2,2/0,3/0,4/1,5/1,6/0,7/0}{
    \node at ({\j+.5},1.71) {$\a$};
    \ifnum\a=1
      \draw[lp arrow] ({\j+.5},1.36) -- ({\j+.5},.59);
    \fi
    \ifnum\a=2
      \draw[lp arrow] ({\j+.35},1.36) -- ({\j+.35},.59);
      \draw[lp arrow] ({\j+.65},1.36) -- ({\j+.65},.59);
    \fi
  }
  \node[anchor=west] at (9.4,1.71) {arrivals $a_j$};
  \draw[lp boundary] (1,-.35) -- (1,2.85);
  \draw[lp arrow,line width=.95pt] (-.15,2.23) -- (1.72,2.23);
  \node[above,inner sep=2pt] at (.36,2.23) {$c_i=3$};
  \node[below] at (.5,0) {$i-1$};
  \node[below] at (1.5,0) {$i$};
  \node[below] at (7.5,0) {$i+6$};
  \node[below] at (8.5,0) {$i+7$};
  \draw[lp brace,decoration={brace,mirror,amplitude=3pt}] (1,-.68) -- (8,-.68)
     node[midway,below=5pt] {$\ell_i=7$};
  \draw[lp brace] (1,3.0) -- (8,3.0) node[midway,above=5pt] {$r=7,\quad A^+_r(i)=4$};
  \node[anchor=west,align=left] at (9.4,0) {$c_i+A^+_r(i)=7$\\[2pt]
        $A^+_r(i)>r/2$};
\end{tikzpicture}
\par\smallskip
{\small\bfseries (b) Forward intervals\par}
\endgroup
\vspace{10pt}
\caption{{The two combinatorial inequalities (Lemmas~\ref{L-c-count} and~\ref{L-l-count}). (a) The surplus of the interval of length $\ell=2$ is $c_i=3$. Extending it to the left gives at least three overloaded intervals, of lengths $2,3,4$. (b) Every occupied prefix of length $r$ receives at least $r$ keys, counting the $c_i$ keys crossing into it. For $\beta=1/2$, the prefix of length $r=7$ is longer than $c_i/(1-\beta)=6$, so it must satisfy $A^+_r(i)>\beta r$. Shaded cells are occupied; the numbers in (a) and above the cells in (b) are arrivals. Both panels use the same example.}}
\label{fig-combinatorial}
\end{figure}
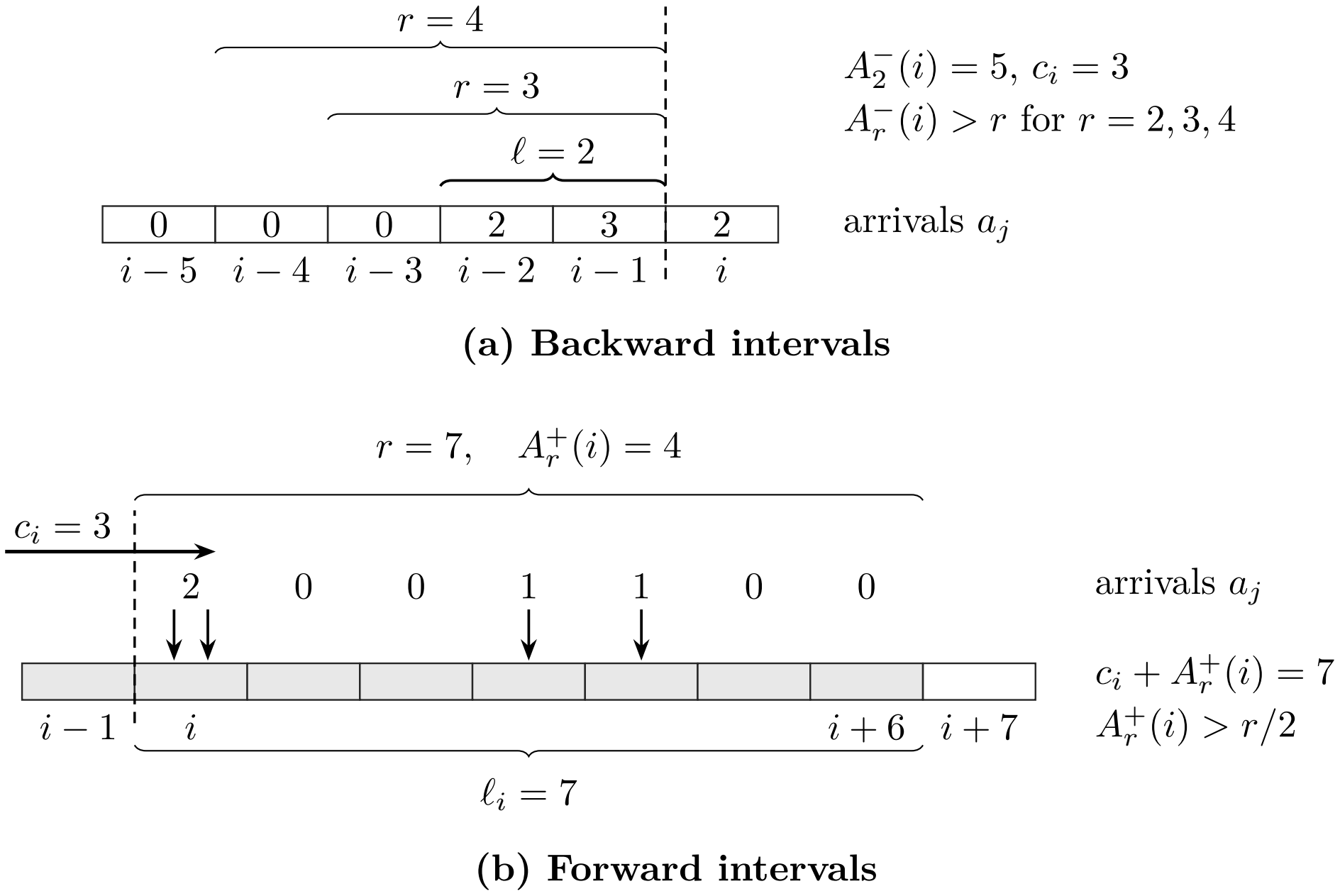
\endgroup

\section{Linear probing with limited independence}\label{S-limited}

As mentioned, the assumption that the hash function used by linear probing is completely random is extremely unrealistic. We thus analyze linear probing under the much more realistic assumption that the hash function used is chosen from a uniform $t$-independent family of hash functions, a notion that we {{define}} next.

\begin{definition}[Uniform $t$-independent families of hash functions]\label{D-independent}
    A family $H$ of hash functions from some universe~$\mathcal{K}$, where $|\mathcal{K}|\ge t$, to $[m]=\{0,1,\ldots,m-1\}$ is said to be \emph{uniform $t$-independent} if and only if for every $t$ distinct keys $k_1,k_2,\ldots,k_t\in \mathcal{K}$ and every not necessarily distinct $y_1,y_2,\ldots,y_t\in [m]$ we have
    \[ \Pr_{h\in H}[h(k_1)=y_1\,,\,h(k_2)=y_2\,,\,\dots\,,\,h(k_t)=y_t] \EQ \frac{1}{m^t} \;.\]
\end{definition}

Note that uniform $t$-independence implies uniform $s$-independence for every $1\le s\le t$. In particular, for $s=1$, we get that $\Pr_{h\in H}[h(k)=y]=\frac{1}{m}$, for every $k\in \mathcal{K}$ and every $y\in [m]$. This justifies the term \emph{uniform}. A family~$H$ of hash {{functions}} is \emph{$t$-independent}, without requiring uniformity, if
    \[ \Pr_{h\in H}[h(k_1)=y_1\,,\,h(k_2)=y_2\,,\,\dots\,,\,h(k_t)=y_t] \EQ \prod_{j=1}^t \Pr_{h\in H}[h(k_j)=y_j] \;,\]
for every $t$ distinct keys $k_1,k_2,\ldots,k_t\in \mathcal{K}$ and every not necessarily distinct $y_1,y_2,\ldots,y_t\in [m]$. We use this weaker definition in Section~\ref{S-almost-uniform}.

We analyze linear probing under the assumption that the hash function is randomly chosen from a uniform $4$- or $5$-independent family of hash functions. In this section we give a simple proof that, {{when the load factor~$\alpha=\frac{n}{m}$ is bounded away from~$1$}}, uniform $4$-independence suffices to obtain linear expected construction cost, and uniform $5$-independence suffices to obtain constant expected operation costs. In Section~\ref{S-limited-tight} we refine the analysis to obtain bounds that match the asymptotic bounds obtained in Section~\ref{S-full} under full randomness. In Section~\ref{S-almost-uniform} we show that almost-uniformity suffices.

As in the previous sections, {let~$K$} be a set of~$n$ distinct keys. In contrast with the full randomness case, the expected costs may now depend on the set~$K$, the keys involved in the operations, their order of insertion, and the family~$H$ from which the hash function is chosen. {For each such fixed choice, expectations are taken over the random choice of~$h$ from~$H$. We continue to use the notation of Definition~\ref{D-cost}, suppressing these additional dependencies, as the bounds obtained below hold for all such choices satisfying the stated assumptions.} The constants implicit in the $O$-notation are absolute constants, independent also of~$\alpha$.

\subsection{Bounding the number of arrivals}

Our analysis relies on the trivial Markov inequality which we state here for completeness.

\begin{lemma}[Markov inequality]
    If $X\ge 0$ is a random variable and $t>0$, then \[\Pr[X\ge t]\LE \frac{\Exp[X]}{t}\;.\]
\end{lemma}

By applying Markov's inequality to the non-negative random variable $X^4$, we get:
\begin{corollary}
    For any random variable $X$ and $t>0$, \[\Pr[|X|\ge t]\LE \frac{\Exp[X^4]}{t^4}\;.\]
\end{corollary}

The notion of \emph{excesses} plays a central role in our limited independence analysis.

\begin{definition}[Excess]
    For an interval~$I$ we let
    \[ Z(I)\EQ A(I)-\alpha|I|\;.\]
\end{definition}

Note that $A(I)$ and $Z(I)$ are random variables that depend on the random hash function~$h$ used. If~$h$ is chosen from a uniform family of hash functions, then $\alpha|I|$ is the expected number of keys mapped into~$I$. Thus, $Z(I)$ is the \emph{excess} number of keys mapped into~$I$.

{The following fourth-moment calculation is standard; it is the probabilistic ingredient used by Pagh, Pagh and Ru{\v z}i{\'c}~\cite[Lemma~2.1]{PaghEtAl2011}.}

\begin{lemma}\label{L-Z}
    For every interval~$I$ of length~$r$, if the hash function~$h$ is {randomly} chosen from a uniform {$4$}-independent family of hash functions then
    \[\Exp[Z(I)^4] \LE \alpha r+3\alpha^2r^2 \LE 4\alpha r^2 \;.\]
\end{lemma}

\begin{proof}
    {Let~$p=\frac{r}{m}$}. We have $Z(I)=\sum_{k\in K} Y_k$, where
    \[ Y_k \EQ [h(k)\in I]-p \EQ \begin{cases}1-p & \text{with probability } p \\
    -p & \text{with probability } 1-p\end{cases} \;.\]
    {Here $[h(k)\in I]$ is the indicator of the event $h(k)\in I$, i.e., it is~$1$ if $h(k)\in I$ and~$0$ otherwise.}
    The random variables $Y_k$ are {$4$}-independent, $\Exp[Y_k]=0$, and since $|Y_k|\le 1$,
    \[ \Exp[Y_k^4] \LE \Exp[Y_k^2] \EQ p(1-p) \LE p \;.\]
    Expanding the fourth power, we get
    \begingroup
    \[ \Exp[Z(I)^4] \EQ \sum_{k_1,k_2,k_3,k_4\in K}\Exp[Y_{k_1}Y_{k_2}Y_{k_3}Y_{k_4}]
        \EQ \sum_{k\in K}\Exp[Y_k^4]+3\sum_{k_1\ne k_2\in K}\Exp[Y_{k_1}^2]\Exp[Y_{k_2}^2]\;, \]
    \endgroup
    since each term in which one of the keys appears only once vanishes. Thus,
    \[ \Exp[Z(I)^4] \LE np+3n^2p^2 \EQ \alpha r+3\alpha^2r^2 \LE 4\alpha r^2 \;, \]
    where the last inequality holds also when $r=0$. \qedhere
\end{proof}

\begin{corollary}\label{C-arrivals}
    For every interval~$I$ of length~$r\ge 1$ and every $\beta>\alpha$, if~$h$ is {randomly} chosen from a uniform {$4$}-independent family of hash functions then
    \[ \Pr[A(I)\ge\beta r] \LE \min\left\{1,{\frac{4\alpha}{(\beta-\alpha)^4}\,\frac{1}{r^2}}\right\}\;.\]
\end{corollary}

\begin{proof}
    By Markov's inequality and Lemma~\ref{L-Z},
    \[ \Pr[A(I)\ge\beta r] \EQ \Pr[Z(I)\ge(\beta-\alpha)r] \LE \frac{\Exp[Z(I)^4]}{((\beta-\alpha)r)^4} \LE {\frac{4\alpha}{(\beta-\alpha)^4}\,\frac{1}{r^2}}\;. \qedhere\]
\end{proof}

\subsection{Bounding the number of crossings using \texorpdfstring{{$4$}-independence}{4-independence}}\label{sub-build}

Before proceeding, we need the following elementary lemma.

\begin{lemma}\label{L-sum}
    For every $c\ge 0$, we have
    \[\sum_{t=1}^\infty \min\left\{1,\frac{c}{t^2}\right\} \LE \min\left\{2c,2\sqrt{c}\right\}\;.\]
\end{lemma}

\begin{proof}
    The claim is immediate if $c=0$. For $c>0$, we have
    \[ \sum_{t=1}^\infty\min\left\{1,\frac{c}{t^2}\right\} \LE c\sum_{t=1}^\infty\frac{1}{t^2} \EQ c\,\frac{\pi^2}{6} \LT 2c\;.\]
    Since $\min\{1,\frac{c}{x^2}\}$ is non-increasing in~$x>0$, we also have
    \[ \sum_{t=1}^\infty\min\left\{1,\frac{c}{t^2}\right\} \LE \int_0^{\sqrt c}1\,dx+\int_{\sqrt c}^\infty\frac{c}{x^2}\,dx \EQ {\sqrt{c}+\sqrt{c}\EQ 2\sqrt{c}}\;.\qedhere\]
\end{proof}

\begin{lemma}\label{L-Ec-simple}
    If~$h$ is {randomly} chosen from a uniform {$4$}-independent family of hash functions, then for every $0\le\alpha<1$ and every $0\le i<m$,
    \[ \Exp[c_i] \EQ O\left(\frac{\alpha}{(1-\alpha)^2}\right)\;.\]
\end{lemma}

\begin{proof}
    By Lemma~\ref{L-c-count}, Corollary~\ref{C-arrivals}, with $\beta=1$, and Lemma~\ref{L-sum}, we get
    \begin{align*}
        {\Exp[c_i]} &{\LE \sum_{r=1}^{m-1}\Pr[A_r^-(i)>r]\LE \sum_{r=1}^{m-1}\min\left\{1,\frac{4\alpha}{(1-\alpha)^4}\,\frac{1}{r^2}\right\}}\\
        &\LE \min\left\{\frac{8\alpha}{(1-\alpha)^4},\frac{4\sqrt{\alpha}}{(1-\alpha)^2}\right\}
        \EQ O\left(\frac{\alpha}{(1-\alpha)^2}\right)\;.
    \end{align*}
    The last equality follows as for $\alpha\le\frac12$ we have $1-\alpha\ge\frac12$, while for $\alpha\ge\frac12$ we have $\sqrt{\alpha}\le\sqrt{2}\,\alpha$.
\end{proof}

\begin{theorem}\label{T-BLD-4-simple}
    If~$h$ is {randomly} chosen from a uniform {$4$}-independent family of hash functions and $0\le\alpha<1$, then
    \[ \BLD_{m,n}\EQ O\left(\frac{n}{(1-\alpha)^2}\right) \quad,\quad \HIT_{m,n}(\avg)\EQ O\left(\frac{1}{(1-\alpha)^2}\right)\;,\]
    where the latter bound assumes $n>0$.
\end{theorem}

\begin{proof}
    By Lemma~\ref{L-Ec-simple},
    \[ \Exp[\D]\EQ\sum_{i=0}^{m-1}\Exp[c_i]\EQ O\left(\frac{m\alpha}{(1-\alpha)^2}\right)\EQ O\left(\frac{n}{(1-\alpha)^2}\right)\;.\]
    As in the proof of Theorem~\ref{T-full}, $\BLD_{m,n}=n+\Exp[\D]$ and $\HIT_{m,n}(\avg)=\frac{1}{n}\BLD_{m,n}$, if $n>0$.
\end{proof}

Note that the bound on~$\BLD_{m,n}$ does not imply that the expected cost of each of the~$n$ insertions is constant, even if~$\alpha$ is bounded away from~$1$. In fact, $4$-independence alone is not sufficient to ensure constant expected operation costs, as shown by P{\u a}tra{\c s}cu and Thorup \cite{PatrascuThorup2016}.

\subsection{Bounding the length of occupied runs and the cost of operations}\label{sub-search}

\begin{lemma}\label{L-El-reduction}
    If~$h$ is {randomly} chosen from a uniform {$4$}-independent family of hash functions and $0\le\alpha<1$, then {for every $0\le i<m$,}
    \[ \Exp[\ell_i] \LE \frac{2}{1-\alpha}\Exp[c_i]+O\left(\frac{\alpha}{(1-\alpha)^2}\right)\;.\]
\end{lemma}

\begin{proof}
    Applying Lemma~\ref{L-l-count} with $\beta=\frac{1+\alpha}{2}$, we get
    \begin{align*}
        \Exp[\ell_i] &\LE \frac{2}{1-\alpha}\Exp[c_i]+\sum_{r=1}^{m-1}\Pr[A_r^+(i)>\beta r]\\
        &\LE \frac{2}{1-\alpha}\Exp[c_i]+\sum_{r=1}^{m-1}\min\left\{1,{\frac{64\alpha}{(1-\alpha)^4}\,\frac{1}{r^2}}\right\}\\
        &\LE \frac{2}{1-\alpha}\Exp[c_i]+\min\left\{\frac{128\alpha}{(1-\alpha)^4},\frac{16\sqrt\alpha}{(1-\alpha)^2}\right\}\;,
    \end{align*}
    where we used Corollary~\ref{C-arrivals} and Lemma~\ref{L-sum}. The claim follows, as in the proof of Lemma~\ref{L-Ec-simple}, by considering separately the cases $\alpha\le\frac12$ and $\alpha\ge\frac12$.
\end{proof}

\begin{corollary}\label{C-El-simple}
    If~$h$ is {randomly} chosen from a uniform {$4$}-independent family of hash functions and $0\le\alpha<1$, then {for every $0\le i<m$,}
    \[ \Exp[\ell_i] \EQ O\left(\frac{\alpha}{(1-\alpha)^3}\right)\;.\]
\end{corollary}

\begin{proof}
    Immediate from Lemmas~\ref{L-Ec-simple} and~\ref{L-El-reduction}.
\end{proof}

\begin{theorem}\label{T-INS-5-simple}
    If~$h$ is {randomly} chosen from a uniform {$5$}-independent family of hash functions and $0\le\alpha<1$, then
    \[ \INS_{m,n}\EQ\MIS_{m,n}\EQ 1+O\left(\frac{\alpha}{(1-\alpha)^3}\right)\;,\]
    where both costs refer to the same specified key not in the table.
    Let $\HIT_{m,n}(j)$ denote the expected number of probes in a
successful search for the $j$-th inserted key, after all~$n$ keys
have been inserted. Then, for every $1\le j\le n$,
\[
    \HIT_{m,n}(j) \EQ \INS_{m,j-1}
    \EQ 1+O\left(\frac{\alpha}{(1-\alpha)^3}\right)\;.
\]
\end{theorem}

\begin{proof}
    {Let~$k\notin K$}. The number of probes performed when inserting~$k$, or when performing an unsuccessful search for~$k$, is $1+\ell_{h(k)}$. Conditioning on $h(k)=i$ leaves the hash values of the keys of~$K$ uniform and {$4$}-independent. Thus, by Corollary~\ref{C-El-simple},
    \[ {\Exp[\ell_{h(k)}]\EQ \sum_{i=0}^{m-1}\Pr[h(k)=i] \, \Exp[\ell_i\mid h(k)=i]\EQ O\left(\frac{\alpha}{(1-\alpha)^3}\right)\;.}\]
In plain linear probing, subsequent insertions do not move a key,
so a successful search for it performs exactly the probes performed
when the key was inserted. Thus $\HIT_{m,n}(j)=\INS_{m,j-1}$.
Applying the insertion bound to the first $j-1$ keys gives the
successful-search bound, since their load factor~$\frac{j-1}{m}$ is at most~$\alpha$. {{Here $\INS_{m,j-1}$ refers to inserting the same $j$-th key after the first $j-1$ keys.}}
\end{proof}

Theorems~\ref{T-BLD-4-simple} and~\ref{T-INS-5-simple} thus give linear expected construction time using $4$-independence and constant expected operation costs using $5$-independence, for every load factor~$\alpha$ bounded away from~$1$. In the next section we improve the dependence of the bounds on~$\alpha$.

\section{Tight bounds for linear probing with limited independence}\label{S-limited-tight}

To obtain asymptotically tight bounds on the operation costs, it suffices to improve the bound on~$\Exp[c_i]$ given in Lemma~\ref{L-Ec-simple}. Indeed, a bound on~$\Exp[c_i]$ implies a bound on the total displacement~$\D$ and, by Lemma~\ref{L-El-reduction}, also on~$\Exp[\ell_i]$. The main additional ingredient is the following simple maximal inequality.

\subsection{A maximal inequality}

For every {integer}~$0\le r\le m$ and every $0\le i<m$, let
\[ Z_r(i)\EQ Z([i-r,i))\EQ A_r^-(i)-\alpha r\;.\]
For every {integer}~$L\ge 0$, let
\[ M_L(i)\EQ\max_{0\le r\le\min\{L,m\}}|Z_r(i)|\;,\]
{In particular, $M_0(i)=0$ and $M_L(i)=M_m(i)$ for $L\ge m$.}

{The type of maximal moment bound proved in the next lemma is classical; see, e.g., M{\'o}ricz~\cite[Theorem~1]{Moricz1976}. We give a direct proof with an explicit constant.}

\begin{lemma}\label{L-M}
    If~$h$ is {randomly} chosen from a uniform {$4$}-independent family of hash functions, then for every $0\le\alpha\le 1$, $0\le i<m$ and {every integer $L\ge0$},
    \[ \Exp[M_L(i)^4] \LE C\,\alpha L^2\;,\]
    where we can take $C=512$.
\end{lemma}

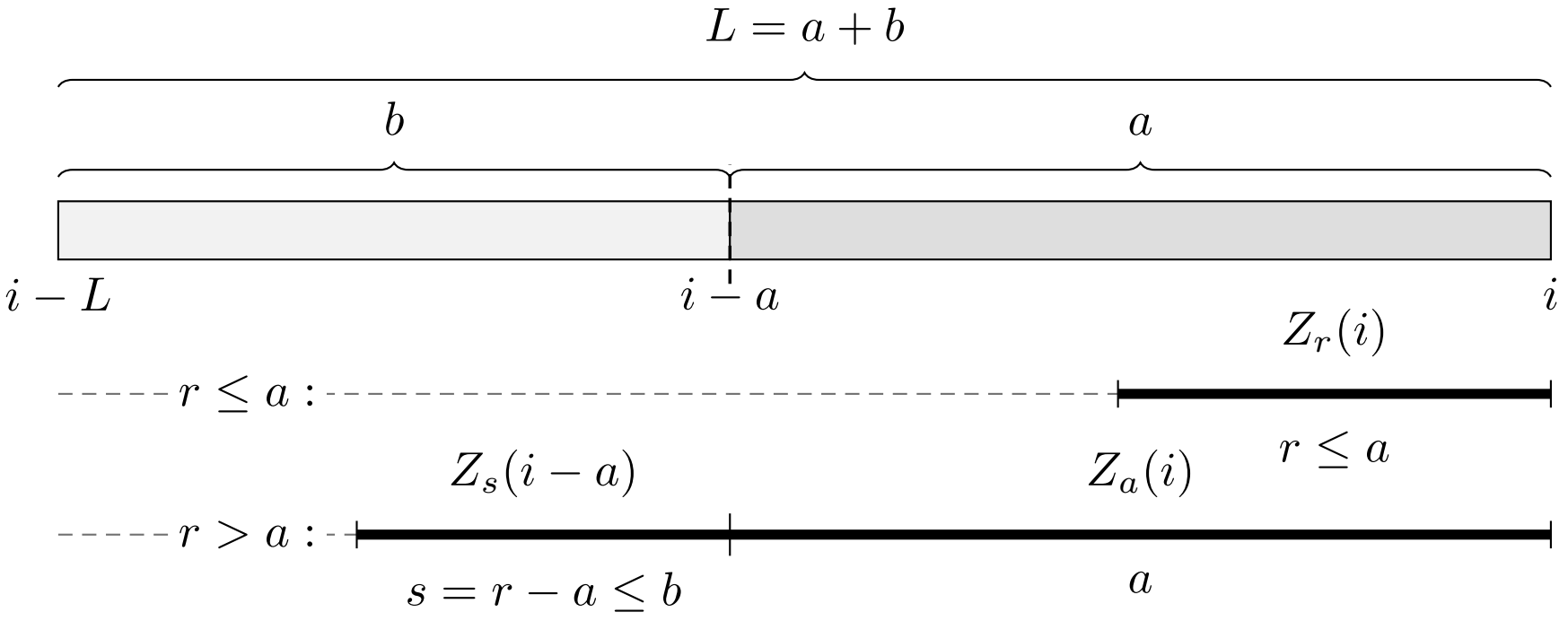
\begin{figure}[t]
\centering
\begingroup
\begin{tikzpicture}[x=1.10cm,y=.78cm,font=\small,color=black]
  \draw[draw=black,fill=black!5] (0,0) rectangle (4.5,.55);
  \draw[draw=black,fill=black!13] (4.5,0) rectangle (10,.55);
  \draw[lp boundary] (4.5,-.23) -- (4.5,.9);
  \node[below] at (0,0) {$i-L$};
  \node[below] at (4.5,0) {$i-a$};
  \node[below] at (10,0) {$i$};
  \draw[lp brace] (0,.78) -- (4.5,.78) node[midway,above=5pt] {$b$};
  \draw[lp brace] (4.5,.78) -- (10,.78) node[midway,above=5pt] {$a$};
  \draw[lp brace] (0,1.63) -- (10,1.63) node[midway,above=5pt] {$L=a+b$};
  \draw[draw=black!55,densely dashed] (0,-1.27) -- (10,-1.27);
  \draw[line width=2.1pt] (7.1,-1.27) -- (10,-1.27);
  \draw (7.1,-1.40) -- (7.1,-1.14) (10,-1.40) -- (10,-1.14);
  \node[above=4pt] at (8.55,-1.27) {$Z_r(i)$};
  \node[below=4pt] at (8.55,-1.27) {$r\le a$};
  \draw[draw=black!55,densely dashed] (0,-2.6) -- (10,-2.6);
  \draw[line width=2.1pt] (2,-2.6) -- (4.5,-2.6);
  \draw[line width=2.1pt] (4.5,-2.6) -- (10,-2.6);
  \draw (2,-2.73) -- (2,-2.47) (4.5,-2.80) -- (4.5,-2.40) (10,-2.73) -- (10,-2.47);
  \node[above=4pt] at (3.25,-2.6) {$Z_s(i-a)$};
  \node[above=4pt] at (7.25,-2.6) {$Z_a(i)$};
  \node[below=4pt] at (3.25,-2.6) {$s=r-a\le b$};
  \node[below=4pt] at (7.25,-2.6) {$a$};
  \node[anchor=east,fill=white,inner sep=2pt] at (1.8,-1.27) {$r\le a:$};
  \node[anchor=east,fill=white,inner sep=2pt] at (1.8,-2.6) {$r>a:$};
\end{tikzpicture}
\endgroup
\vspace{10pt}
\caption{{The partition used in the proof of Lemma~\ref{L-M}. If $r\le a$, then $|Z_r(i)|\le M_a(i)$. If $r=a+s>a$, then the suffix of length~$r$ is the union of the right interval of length~$a$ and a suffix of length~$s$ of the left interval. Thus $|Z_r(i)|\le |Z_a(i)|+M_b(i-a)$.}}
\label{fig-maximal}
\end{figure}

\begin{proof}
    {We prove the claim, with $C=512$, by induction on~$L$, for $1\le L\le m$.} For $L=1$ the claim follows directly from Lemma~\ref{L-Z}. For $L>1$, {let~$a=\ceil{L/2}$} and $b=\floor{L/2}$. Note that $b\le a\le 2b$. {Split $[i-L,i)$ into $[i-L,i-a)$ and $[i-a,i)$ of lengths~$b$ and~$a$, respectively (see Figure~\ref{fig-maximal}).} By additivity of~$Z$, for every $0\le s\le b$ we have
    \[ Z_{a+s}(i)\EQ Z_a(i)+Z_s(i-a)\;,\]
    and hence
    \[ M_L(i)\LE\max\{M_a(i),\,|Z_a(i)|+M_b(i-a)\}\;.\]
    By convexity of the function $x\mapsto x^4$, for every $u,v\ge0$,
    \[ (u+v)^4\LE\frac34\left(\frac{4u}{3}\right)^4+\frac14(4v)^4\EQ\frac{64}{27}u^4+64v^4\LE\frac52u^4+64v^4\;.\]
    Thus,
    \[ M_L(i)^4\LE M_a(i)^4+\frac52 M_b(i-a)^4+64|Z_a(i)|^4\;.\]
    Taking expectations and using the induction hypothesis and Lemma~\ref{L-Z}, we get
    \begin{align*}
        \Exp[M_L(i)^4] &\LE C\alpha a^2+\frac52 C\alpha b^2+256\alpha a^2\\
        &\EQ C\alpha\left(\frac32 a^2+\frac52 b^2\right)\LE C\alpha(a+b)^2\EQ C\alpha L^2\;,
    \end{align*}
    where we used the fact that $3a^2+5b^2-2(a+b)^2=(a-b)(a-3b)\le0$. This completes the induction. {The cases $L=0$ and $L>m$ follow immediately from the definition of~$M_L(i)$.}
\end{proof}

{For real $L\ge0$, {let~$M_L(i)\EQ M_{\floor{L}}(i)$}. The bound of Lemma~\ref{L-M} clearly holds also for real $L\ge0$.}

{The constant $C=512$ can be improved by partitioning the interval into two unequal parts. For example, taking $b=\floor{L/8}$ and $a=L-b$ for $L>64$, so that $7b\le a\le8b$, and using $(u+v)^4\le8(u^4+v^4)$, gives $C=256$. For $L\le64$ this bound follows directly by summing the fourth-moment bounds for the individual suffixes. We prefer the simpler, nearly equal partition used above.}

\subsection{Bounding the number of crossings and the lengths of occupied runs}

\begin{lemma}\label{L-Pc}
    If~$h$ is {randomly} chosen from a uniform {$4$}-independent family of hash functions, then for every $0\le\alpha<1$, $0\le i<m$ and $t>0$,
    \[ \Pr[c_i\ge t]\EQ O\left({\frac{\alpha}{(1-\alpha)^2}\,\frac{1}{t^2}}\right)\;.\]
\end{lemma}

\begin{proof}
    By Lemma~\ref{L-ci}, we have
    \[ c_i\EQ\max_{0\le r<m}(A_r^-(i)-r)\EQ\max_{0\le r<m}(Z_r(i)-(1-\alpha)r)\;.\]
    \begingroup
    {Let~$R=\frac{t}{1-\alpha}$}. If $c_i\ge t$, then there is an $r>0$ such that $Z_r(i)\ge t+(1-\alpha)r$. {Let~$j\ge1$} be the integer for which $(j-1)R<r\le jR$. Then
    \[ M_{jR}(i)\GE Z_r(i)\GE t+(1-\alpha)(j-1)R\EQ jt\;.\]
    Thus, by the union bound, Markov's inequality and Lemma~\ref{L-M},
    \[ \Pr[c_i\ge t] \LE \sum_{j=1}^{\infty}\Pr[M_{jR}(i)\ge jt]\LE \sum_{j=1}^{\infty}\frac{C\alpha(jR)^2}{(jt)^4}
        \EQ \frac{C\alpha}{(1-\alpha)^2t^2}\sum_{j=1}^{\infty}\frac{1}{j^2}\LE\frac{2C\alpha}{(1-\alpha)^2}\,\frac{1}{t^2}\;.\qedhere \]
    \endgroup
\end{proof}

\begin{lemma}\label{L-Ec}
    If~$h$ is {randomly} chosen from a uniform {$4$}-independent family of hash functions and $0\le\alpha<1$, then {for every $0\le i<m$,}
    \[ \Exp[c_i]\EQ O\left(\frac{\alpha}{1-\alpha}\right)\; .\]
\end{lemma}

\begin{proof}
    By Lemmas~\ref{L-Pc} and~\ref{L-sum}, for some absolute constant $c>0$, we have
    \begingroup
    \[ \Exp[c_i]\EQ\sum_{t\ge1}\Pr[c_i\ge t]\LE\sum_{t\ge1}\min\left\{1,\frac{c\alpha}{(1-\alpha)^2}\,\frac{1}{t^2}\right\}
        \LE 2\min\left\{\frac{c\alpha}{(1-\alpha)^2},\frac{\sqrt{c\alpha}}{1-\alpha}\right\}\EQ O\left(\frac{\alpha}{1-\alpha}\right)\;. \]
    \endgroup
    The last equality follows as for $\alpha\le\frac12$ we have $(1-\alpha)^2\ge\frac12(1-\alpha)$, and for $\alpha\ge\frac12$ we have $\sqrt{\alpha}\le\sqrt2\,\alpha$.
\end{proof}

\begin{lemma}\label{L-El}
    If~$h$ is {randomly} chosen from a uniform {$4$}-independent family of hash functions and $0\le\alpha<1$, then {for every $0\le i<m$,}
    \[ \Exp[\ell_i]\EQ O\left(\frac{\alpha}{(1-\alpha)^2}\right)\;.\]
\end{lemma}

\begin{proof}
    Immediate from Lemmas~\ref{L-Ec} and~\ref{L-El-reduction}.
\end{proof}

We can also obtain a tail bound on~$\ell_i$ similar to the tail bound on~$c_i$.

\begin{lemma}\label{L-Pl}
    If~$h$ is {randomly} chosen from a uniform {$4$}-independent family of hash functions and $0\le\alpha<1$, then for every {$0\le i<m$ and every }integer $t\ge1$,
    \[ \Pr[\ell_i\ge t]\EQ O\left({\frac{\alpha}{(1-\alpha)^4}\,\frac{1}{t^2}}\right)\;.\]
\end{lemma}

\begin{proof}
    We may assume that $t\le n<m$, as otherwise the probability is~$0$. {By Lemma~\ref{L-l-characterization}, if $\ell_i\ge t$, then $c_i+A_t^+(i)\ge t$.} Thus, either $c_i\ge\frac{(1-\alpha)t}{2}$ or $A_t^+(i)\ge\frac{1+\alpha}{2}t$. Applying Lemma~\ref{L-Pc} to the first event and Corollary~\ref{C-arrivals} to the second event, we get
    \[ \Pr[\ell_i\ge t]\LE \Pr\left[c_i\ge\frac{(1-\alpha)t}{2}\right]+\Pr\left[A_t^+(i)\ge\frac{1+\alpha}{2}t\right]\EQ O\left({\frac{\alpha}{(1-\alpha)^4}\,\frac{1}{t^2}}\right)\;.\qedhere\]
\end{proof}

\subsection{Construction and operation costs}\label{sub-operation-costs}

\begin{theorem}\label{T-BLD-4}
    If~$h$ is {randomly} chosen from a uniform {$4$}-independent family of hash functions and $0\le\alpha<1$, then
    \[ \BLD_{m,n}\EQ n + O\left(\frac{n}{1-\alpha}\right)\quad,\quad\HIT_{m,n}(\avg)\EQ O\left(\frac{1}{1-\alpha}\right)\;,\]
    where the latter bound assumes $n>0$.
\end{theorem}
Improved bounds on $\BLD_{m,n}$ and $\HIT_{m,n}(\avg)$ for small values of~$\alpha$ are given in Corollary~\ref{C-small-alpha}.

\begin{proof}
    The claim follows from Lemma~\ref{L-Ec}, as in the proof of Theorem~\ref{T-BLD-4-simple}.
\end{proof}

\begin{theorem}\label{T-INS-5}
    If~$h$ is {randomly} chosen from a uniform {$5$}-independent family of hash functions and $0\le\alpha<1$, then
    \[ \INS_{m,n}\EQ\MIS_{m,n}\EQ 1+O\left(\frac{\alpha}{(1-\alpha)^2}\right)\;,\]
    {{where both costs refer to the same specified key not in the table. Furthermore, for every $1\le j\le n$,}}
    \[
    \HIT_{m,n}(j) \EQ \INS_{m,j-1}
    \EQ 1+O\left(\frac{\alpha}{(1-\alpha)^2}\right)\;.
\]
\end{theorem}

\begin{proof}
    The claim follows from Lemma~\ref{L-El}, as in the proof of Theorem~\ref{T-INS-5-simple}.
\end{proof}

The bounds in Theorems~\ref{T-BLD-4} and~\ref{T-INS-5} match the asymptotic operation-cost bounds obtained under full randomness in Section~\ref{S-full} when $\alpha$ is bounded away from~$0$. In particular, their dependence on~$1-\alpha$ cannot be improved in general, as the completely random family is of course uniform and both {$4$}-independent and {$5$}-independent. Here tightness refers to the dependence on the load factor in the large-table regime, rather than to the constant factors.

\subsection{\texorpdfstring{{Small load factors}}{Small load factors}}\label{sub-load-refinements}

\begingroup
The bound on the expected number of crossings $\Exp[c_i]$ under uniform {$4$-independence} can be improved by a factor of~$\alpha$, which is significant for small values of~$\alpha$. The resulting bound asymptotically matches the bound obtained in Corollary~\ref{C-full-crossings-runs} under full randomness.

\begin{lemma}\label{L-Ec-refined}
    If~$h$ is randomly chosen from a uniform $4$-independent family of hash functions, then for every $0\le\alpha<1$ and every $0\le i<m$,
    \[ \Exp[c_i]\EQ O\left(\frac{\alpha^2}{1-\alpha}\right)\;.\]
\end{lemma}

\begin{proof}
    For $\alpha\ge\frac12$, the claim follows from Lemma~\ref{L-Ec}, so assume $\alpha\le\frac12$. Fix an integer~$1\le r\le m$ and an interval~$I$ with $|I|=r$, and write~$p=\frac{r}{m}$ and $Z=Z(I)=A(I)-\alpha r$. Expanding as in the proof of Lemma~\ref{L-Z}, we get
    \[ \Exp[Z^2(Z-1)^2]\EQ np^2(1-p)(1+3p)+3n(n-1)p^2(1-p)^2\LE3\alpha^2r^2\;,\]
    where we used $(1-p)(1+3p)\le3$. If $A(I)>r$, then $A(I)\ge r+1$, and hence $Z\ge r+1-\alpha r\ge1+\frac{r}{2}$, so $Z(Z-1)\ge \frac{r^2}{4}$. Thus, by Markov's inequality,
    \[ \Pr[A(I)>r]\LE\frac{16\Exp[Z^2(Z-1)^2]}{r^4}\LE48\alpha^2\,\frac{1}{r^2}\;.\]
    Lemmas~\ref{L-c-count} and~\ref{L-sum} now give
    \[ \Exp[c_i]\LE\sum_{r=1}^{m-1}\Pr[A_r^-(i)>r]\LE48\alpha^2\sum_{r=1}^{\infty}\frac1{r^2}\LE96\alpha^2\;.\qedhere\]
\end{proof}

The dependence on~$\alpha$ in Lemma~\ref{L-Ec-refined} is optimal for small load factors: under full randomness, Corollary~\ref{C-full-crossings-runs} gives $\Exp[c_i]\ge\binom n2/m^2\ge\alpha^2/4$ whenever $n\ge2$.
More precisely, under uniform $4$-independence it can actually be shown that
\[ \Exp[c_i]\EQ\frac{\binom n2}{m^2}+O(\alpha^3)\quad\text{for }0\le\alpha\le\frac12\;.\]

\begin{corollary}\label{C-small-alpha}
    {If~$h$ is randomly chosen from a uniform $4$-independent family of hash functions and $0\le\alpha<1$, then}
    \[ \BLD_{m,n}\EQ n+O\left(\frac{\alpha n}{1-\alpha}\right)\quad,\quad\HIT_{m,n}(\avg)\EQ1+O\left(\frac{\alpha}{1-\alpha}\right)\;,\]
    {where the latter bound assumes $n>0$.}
\end{corollary}
{The improved bound on $\Exp[c_i]$ does not improve the order of the bound on $\Exp[\ell_i]$, because of the additive term in Lemma~\ref{L-El-reduction}. By Corollary~\ref{C-full-crossings-runs}, the latter bound is asymptotically tight for each fixed load factor $0<\alpha<1$ as the table size tends to infinity.}

\subsection{\texorpdfstring{{Nearly full tables}}{Nearly full tables}}\label{sub-nearly-full}

\begin{lemma}\label{L-nearly-full}
    If~$h$ is randomly chosen from a uniform $4$-independent family of hash functions, then for every $0\le\alpha\le1$ and every $0\le i<m$,
    \[ \Exp[c_i]\EQ O(\sqrt{n}) \;.\]
\end{lemma}

\begin{proof}
    If $m-n\ge\sqrt n$, Lemma~\ref{L-Ec} gives $\Exp[c_i]=O(\frac{\alpha}{1-\alpha})=O(\frac{n}{m-n})=O(\sqrt n)$. Otherwise, omit any fixed~$\lceil\sqrt{n}\rceil$ keys, and let~$c'_i$ be the number of crossings in the table constructed from the remaining keys using the same hash function. The number of remaining keys $n'$ satisfies $m-n'\ge\sqrt {n'}$. Hence, $\Exp[c'_i]=O(\sqrt n)$. By Lemma~\ref{L-order}, we may insert the $\lceil\sqrt{n}\rceil$ omitted keys last. Each insertion adds at most one crossing at each boundary, so $c_i\le c'_i+\lceil\sqrt{n}\rceil$ and hence $\Exp[c_i]=O(\sqrt n)$.
\end{proof}

\begin{corollary}\label{C-full}
    If~$h$~is randomly chosen from a uniform $4$-independent family of hash functions, then
    \[\BLD_{m,m}\EQ O(m^{3/2}) \quad,\quad \HIT_{m,m}(\avg)\EQ O(\sqrt m) \;.\]
\end{corollary}

The bounds in Corollary~\ref{C-full} are asymptotically tight even under full randomness: Knuth~\cite[p.~528]{Knuth1998Book} gives $\HIT_{m,m}(\avg)\sim\sqrt{\pi/8}\,\sqrt m$, and hence $\BLD_{m,m}\sim\sqrt{\pi/8}\,m^{3/2}$. Janson~\cite[Theorem~1.1(iii)]{Janson2001} proves a limit theorem, with convergence of all moments, for the total displacement when $(m-n)/\sqrt m\to\beta$, for any fixed~$\beta>0$.

\endgroup

\subsection{\texorpdfstring{{{Comparisons with previous proofs using limited independence}}}{Comparisons with previous proofs using limited independence}}

{The sufficiency of $5$-independence for constant expected operation costs was established by Pagh, Pagh and Ru{\v z}i{\'c}~\cite{PaghEtAl2009,PaghEtAl2011}. Their original analysis gives an $O((1-\alpha)^{-13/6})$ bound, while their simplified presentation gives an $O((1-\alpha)^{-5/2})$ bound. P{\u a}tra{\c s}cu and Thorup~\cite[Section~6.4]{PatrascuThorup2012} obtained the optimal $O((1-\alpha)^{-2})$ dependence using fourth-moment estimates. A short analysis for load factors bounded away from~$1$, together with lower bounds showing the insufficiency of $4$-independence, appears in~\cite[Section~2]{PatrascuThorup2016}; see also~\cite{Thorup2017}.} {Our elementary analysis in Section~\ref{S-limited} uses two simple counting inequalities from Section~\ref{S-additional-deterministic}, derived from the characterizations of crossings and occupied runs. To obtain the asymptotically tight dependence on $1-\alpha$, we additionally prove a maximal inequality and use it to bound the tail of~$c_i$.} {Section~\ref{S-almost-uniform} gives a reduction for almost-uniform hash functions that applies under both limited and full independence.}

{The same counting inequalities, using $\Var(A(I))\le\alpha|I|$ instead of the fourth-moment bound, also recover the known $O(n\log(n+1))$ expected construction bound with $2$-independence and $O(1+\log(n+1))$ expected operation bound with $3$-independence, when the load factor is bounded away from~$1$; see~\cite[Section~2]{PatrascuThorup2016}.}

\section{\texorpdfstring{{Linear probing with almost-uniform hash functions}}{Linear probing with almost-uniform hash functions}}\label{S-almost-uniform}

{Using a coupling argument, we reduce the analysis of linear probing with almost-uniform hash functions to the analysis with uniform hash functions on a smaller table. The reduction preserves the degree of independence and applies also when all hash values are mutually independent. Thus, it can also be combined with either the full-randomness analysis of Section~\ref{S-full}, or {the limited-independence analyses of Sections~\ref{S-limited} and~\ref{S-limited-tight}}.}

{Pagh, Pagh and Ru{\v z}i{\'c}~\cite[Section~2 and Theorem~4.3]{PaghEtAl2011} analyze linear probing with nonuniform, key-dependent marginal distributions.}

\subsection{\texorpdfstring{{A coupling reduction}}{A coupling reduction}}\label{sub-almost}

We now consider $t$-independent families of hash functions that are not necessarily uniform. The hash values of any $t$ distinct keys are still assumed to be mutually independent, but their marginal distributions may be {{nonuniform}}, and may depend on the selected keys. (See the remark after Definition~\ref{D-independent}.) As before, we assume $|\mathcal{K}|\ge t$. The following reduction allows us to use the bounds obtained for uniform families without modifying their proofs.

{A \emph{coupling} of two random objects means defining them on a common probability space while preserving the distribution of each. Here we arrange that crossings and occupied-run lengths in the original table are no larger than the corresponding quantities in a uniform table.}

\begin{lemma}[Reduction to uniformity]\label{L-uniform-reduction}
    {Let~$n\le m'\le m$}, where $m'\ge1$, and {let~$h:\mathcal{K}\to[m]$} be a random $t$-independent hash function such that
    \[ \Pr[h(k)=j]\LE\frac{1}{m'}\quad\text{for every }k\in\mathcal{K}\text{ and }j\in[m]\;.\]
    For every cell $i\in[m]$, there is a coupling of $h$ with a uniform $t$-independent hash function $h':\mathcal{K}\to[m']$ such that for every $K\subseteq\mathcal{K}$ with $|K|\le n$,
    \[ c_i(K,h)\LE c_0(K,h')\quad,\quad \ell_i(K,h)\LE\ell_0(K,h')\;.\]
\end{lemma}

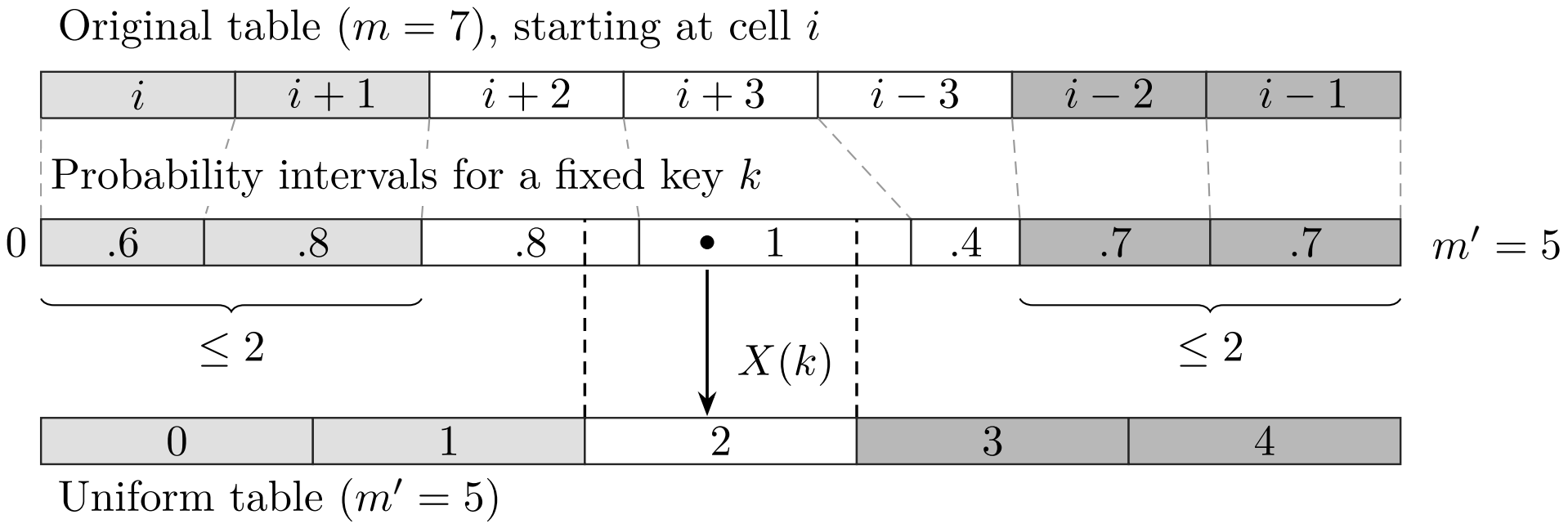
\begin{figure}[t]
\centering
\begin{tikzpicture}[x=1.10cm,y=.67cm,font=\small,color=black]
  \node[anchor=west] at (0,5.3) {Original table ($m=7$), starting at cell $i$};
  \foreach \j/\lab in {0/{i},1/{i+1},2/{i+2},3/{i+3},4/{i-3},5/{i-2},6/{i-1}}{
    \ifnum\j<2\def\cellfill{black!12}\else\ifnum\j>4\def\cellfill{black!28}\else\def\cellfill{white}\fi\fi
    \draw[lp table,fill=\cellfill] ({10*\j/7},4.22) rectangle ({10*(\j+1)/7},4.78);
    \node at ({10*(\j+.5)/7},4.5) {$\lab$};
  }
  \foreach \j/\b in {0/0,1/.6,2/1.4,3/2.2,4/3.2,5/3.6,6/4.3,7/5}{
    \draw[black!40,densely dashed,line width=.4pt] ({10*\j/7},4.22) -- ({2*\b},3.0);
  }
  \node[anchor=west,fill=white,inner sep=2pt] at (0,3.50) {Probability intervals for a fixed key $k$};
  \foreach \j/\a/\b/\w in {0/0/.6/.6,1/.6/1.4/.8,2/1.4/2.2/.8,3/2.2/3.2/1,4/3.2/3.6/.4,5/3.6/4.3/.7,6/4.3/5/.7}{
    \ifnum\j<2\def\cellfill{black!12}\else\ifnum\j>4\def\cellfill{black!28}\else\def\cellfill{white}\fi\fi
    \draw[lp table,fill=\cellfill] ({2*\a},2.44) rectangle ({2*\b},3.0);
    \node at ({\a+\b},2.72) {$\w$};
  }
  \node[left,inner sep=3pt] at (0,2.72) {$0$};
  \node[right,inner sep=7pt] at (10,2.72) {$m'=5$};
  \draw[lp brace,decoration={brace,mirror,amplitude=3pt}] (0,2.04) -- (2.8,2.04)
    node[midway,below=4pt] {$\le 2$};
  \draw[lp brace,decoration={brace,mirror,amplitude=3pt}] (7.2,2.04) -- (10,2.04)
    node[midway,below=4pt] {$\le 2$};
  \draw[lp boundary] (4,.60) -- (4,3.0);
  \draw[lp boundary] (6,.60) -- (6,3.0);
  \foreach \j in {0,...,4}{
    \ifnum\j<2\def\cellfill{black!12}\else\ifnum\j>2\def\cellfill{black!28}\else\def\cellfill{white}\fi\fi
    \draw[lp table,fill=\cellfill] ({2*\j},.04) rectangle ++(2,.56);
    \node at ({2*\j+1},.32) {$\j$};
  }
  \node[anchor=west] at (0,-.39) {Uniform table ($m'=5$)};
  \fill (4.9,2.72) circle[radius=1.6pt];
  \draw[lp arrow] (4.9,2.39) -- (4.9,.62);
  \node[anchor=west,fill=white,inner sep=2pt] at (5.05,1.25) {$X(k)$};
\end{tikzpicture}
\vspace{7pt}
\caption{Coupling almost-uniform hashing into $m$ cells with uniform hashing into $m'$ cells (Lemma~\ref{L-uniform-reduction}). The middle row is a partition of $[0,m')$ for a fixed key, with interval lengths $m'\Pr[h(k)=i+j]\le1$. A uniform point in the selected interval is rounded down to obtain $h'(k)$. The first two (light gray) and last two (darker gray) original cells map into the respective first and last two cells of the smaller table. The same containment holds for every $r\le m'$.}
\label{fig-coupling}
\end{figure}

\begin{proof}
    Fix a cell~$i\in[m]$. For every key $k\in\mathcal{K}$, partition $[0,m')$ into $m$ consecutive half-open intervals of lengths $m'\,\Pr[h(k)=i+j]$, for $j=0,1,\ldots,m-1$, where $i+j$ is interpreted modulo~$m$. If $h(k)=i+j$, select a point $X(k)$ uniformly at random from the $j$-th interval, using independent additional randomness for each key, and {let~$h'(k)=\floor{X(k)}$}.  (See Figure~\ref{fig-coupling}.) As the probability of selecting each interval is proportional to its length, $X(k)$ is uniform in $[0,m')$ and $h'(k)$ is uniform in~$[m']$. Moreover, the $X(k)$'s, and hence the $h'(k)$'s, are $t$-independent, as the original hash values of any $t$ distinct keys and the additional random choices for those keys are mutually independent.

    The length of every interval in the partition is at most~$1$. Thus, for every {integer}~$0\le r\le m'$, a key hashed by~$h$ into the first~$r$ cells starting at~$i$, or into the last~$r$ cells preceding~$i$, is hashed by~$h'$ into the corresponding first or last~$r$ cells of the smaller table. {In the notation of Section~\ref{S-additional-deterministic},}
    \[ A_r^+(i)\LE (A')_r^+(0)\quad,\quad A_r^-(i)\LE (A')_r^-(0)\;,\]
    where the primed quantities refer to the smaller table. Since $|K|\le m'$, an interval of length $m'$ or more cannot have a positive surplus. The inequality $c_i\le c'_0$ thus follows from Lemma~\ref{L-ci}.

    {Since both tables contain the same set~$K$, the inequalities $c_i\le c'_0$ and $A_r^+(i)\le (A')_r^+(0)$ for $r\le |K|\le m'$, together with Lemma~\ref{L-l-characterization}, also imply $\ell_i\le\ell'_0$.}
\end{proof}

Note that the construction of $h'$ depends on~$i$ but not on~$K$, and need not be implemented by the hashing algorithm. {The randomization within a probability interval is an instance of the distributional transform~\cite{Ruschendorf2009}.} In particular, all upper bounds on crossings and lengths of occupied runs {at a specified cell} obtained for uniform $t$-independent families carry over to the original family, with the smaller table size $m'$.

\begingroup
Suppose that $\Pr[h(k)=j]\le\frac{1+\eta}{m}$ for every key~$k$ and cell~$j$, where $\eta\ge0$. Let
\[ m'\EQ\left\lfloor\frac{m}{1+\eta}\right\rfloor\quad,\quad\alpha'\EQ\frac{n}{m'}\;,\]
and assume $m'\ge1$ and $\alpha'<1$. By Lemma~\ref{L-uniform-reduction}, all upper bounds on crossings and occupied-run lengths at a specified cell obtained for uniform families apply with $m'$ and $\alpha'$ replacing $m$ and~$\alpha$. The bounds for operations on specified keys follow by conditioning as before, with the same independence assumptions. For construction and average successful searches, summing over the original table introduces a factor $\frac{m}{m'}<2(1+\eta)$ in the bounds on the additional probes, beyond $n$ and~$1$, respectively. If $\eta$ is bounded by a constant, this factor is absorbed into the big-$O$ notation.
\endgroup

\subsection{\texorpdfstring{{Uniformization}}{Uniformization}}\label{sub-uniformization}
{The following correction is the standard rejection method for generating an unbiased integer in a prescribed range; see, e.g.,~\cite[Section~3]{Lemire2019}.} When almost-uniformity arises from reducing a uniform $t$-independent hash function $g:\mathcal{K}\to[p]$, where $p\ge m$, modulo~$m$, there is also a simple way of obtaining exact uniformity without reducing the table size. Choose independent copies $g_1,g_2,\ldots$ of~$g$ and {let~$h(k)=g_j(k)\bmod m$}, where $j$ is the first index for which $g_j(k)<m\floor{p/m}$. The resulting hash function is uniform and $t$-independent: for any $t$ distinct keys the corresponding sequences of hash values are independent, and the transformation is applied to each sequence separately. {The expected number of hash evaluations is
\[ \frac{p}{m\floor{p/m}}\LT1+\frac{1}{\floor{p/m}}\LE2\;,\]
and hence is $1+O(m/p)$. It is exactly~$1$ when $m$ divides~$p$.} {More generally, known nondegenerate marginal distributions can be uniformized using independent copies and successive interval refinement, as in arithmetic coding; see Han and Hoshi~\cite{HanHoshi1997}. Applying the transformation separately to each key again preserves $t$-independence.} These constructions change the hash function, whereas Lemma~\ref{L-uniform-reduction} gives bounds for the original function.

Adding a common uniform random offset to all hash values, on the other hand, makes the marginals uniform but may destroy independence; it simply rotates the table and hence leaves all operation costs unchanged. More generally, mixtures of $t$-independent families satisfying a common upper bound on the marginal probabilities inherit the same operation-cost bounds, whether or not the mixture itself is $t$-independent.

\section{Linear probing variants with full randomness}\label{S-variants}

In this section we extend the full-randomness analysis of Section~\ref{S-full} to include deletions and to cover the {hash-ordered} variant of linear probing. As in Section~\ref{S-full}, we assume that the hash function~$h$ used is completely random. {The operation sequence and its keys are fixed independently of~$h$.} It is possible to obtain limited randomness versions of the results obtained in this section using the techniques of Sections~\ref{S-limited} and~\ref{S-limited-tight}. To keep this note short, we do not pursue this direction.

Definition~\ref{D-cost} defines $\BLD_{m,n}$, $\INS_{m,n}$, $\HIT_{m,n}(\avg)$ and $\MIS_{m,n}$ as the expected costs of the corresponding operations in plain, i.e., non-ordered, linear probing. As explained there, we add the superscript~$\HO$ when referring to hash-ordered linear probing. In view of Lemma~\ref{L-order}, we have $\BLD_{m,n}=\BLDH_{m,n}$, $\INS_{m,n}=\INSH_{m,n}$ and $\HIT_{m,n}(\avg)=\HITH_{m,n}(\avg)$. See Table~\ref{T-common}.

We let the \emph{rank} of a key~$k$, with respect to the set~$K$ of keys currently in the table, be $r=|\{k'\in K\mid k'<k\}|$. Thus the rank of a key currently in the table is between $0$ and $n-1$, while the rank of a key not in the table is between $0$ and~$n$. We use a parenthesized argument $(j)$ to refer to the $j$-th inserted key and a bracketed argument $[r]$ to refer to a key of rank~$r$.

\begin{definition}[Cost of successful look-ups]
\mbox{}
\begin{itemize}
    \item {Let~$\HIT_{m,n}(j)$} be the expected number of probes while looking for the $j$-th key in the table in insertion order, where $1\le j\le n$. Keys that were inserted and deleted are ignored. Keys that are reinserted do not retain their previous position in the insertion order.
    \item {Let~$\HITH_{m,n}[r]$} be the expected number of probes while looking for the key of rank~$r$ currently in the table when hash-ordered linear probing is used.
    \item {Let~$\HIT_{m,n}(\max)=\max_{1\le j\le n}\HIT_{m,n}(j)$} and $\HITH_{m,n}(\max)=\max_{0\le r<n}\HITH_{m,n}[r]$.
\end{itemize}
\end{definition}

\begin{definition}[Cost of unsuccessful look-ups]
    {Let~$\MISH_{m,n}[r]$} be the expected number of probes while looking for a key of rank~$r$ not in the table when hash-ordered linear probing is used. Let
    \[ \MISH_{m,n}(\max)\EQ\max_{0\le r\le n}\MISH_{m,n}[r]\quad,\quad
       \MISH_{m,n}(\avg)\EQ\frac{1}{n+1}\sum_{r=0}^n\MISH_{m,n}[r]\;.\]
\end{definition}

\begin{table}[t]
\begin{center}
\renewcommand{\arraystretch}{1.6}
\begin{tabular}{|c|}
\hline
Inserting a new key into an $n$-key table \\[-2pt]
$\INS_{m,n}\EQ \INSH_{m,n} \EQ \frac{1+Q_1(m,n)}{2}$
\\
\hline
Looking for a random key currently in the table \\[-2pt]
$\HIT_{m,n}(\avg) \EQ \HITH_{m,n}(\avg) \EQ \frac{1+Q_0(m,n-1)}{2}$
\\
\hline
Building a table with $n$ keys \\[-2pt]
$\BLD_{m,n} \EQ \BLDH_{m,n} \EQ n\,\HIT_{m,n}(\avg) \EQ n\,\frac{1+Q_0(m,n-1)}{2}$
\\
\hline
\end{tabular}
\end{center}
\vspace*{10pt}
\caption{Summary of the results obtained in Section~\ref{S-full}. The expected insertion times, average expected successful look-up times and expected construction times are the same for plain linear probing and hash-ordered linear probing. {{The insertion formula assumes $0\le n<m$, and the other two formulas assume $1\le n\le m$. Also, $\BLD_{m,0}=0$.}}}\label{T-common}
\end{table}

For unsuccessful searches and insertions, we take maxima and uniform averages of the cost formulas over all ranks \(0,\ldots,n\), whether or not every rank is attained by a key in \(\mathcal K\setminus K\).
In plain linear probing the expected unsuccessful look-up cost is independent of the rank, and we simply use $\MIS_{m,n}$.

\begin{definition}[Cost of deletions and swaps]
\mbox{}
\begin{itemize}
    \item {Let~$\DEL_{m,n}(j)$} be the expected number of probes needed to delete the $j$-th inserted key when plain linear probing is used, and {let~$\DELH_{m,n}[r]$} be the corresponding expected cost for the key of rank~$r$ when hash-ordered linear probing is used. The probes counted include both the successful look-up and the subsequent backward-shifting process. The maximum and average of these expectations are denoted by the suffixes $(\max)$ and $(\avg)$, respectively. If the expectations do not depend on~$j$ or~$r$, we omit the suffix.
    \item {Let~$\SWPH_{m,n}[r]$} be the expected number of swaps when inserting a new key of rank~$r$ into a table containing~$n$ keys using hash-ordered linear probing. The final placement into an empty cell is not counted as a swap. Let
    \[ \SWPH_{m,n}(\max)\EQ\max_{0\le r\le n}\SWPH_{m,n}[r]\quad,\quad
       \SWPH_{m,n}(\avg)\EQ\frac{1}{n+1}\sum_{r=0}^n\SWPH_{m,n}[r]\;.\]
\end{itemize}
\end{definition}

In plain linear probing we have $\HIT_{m,n}(j)=\INS_{m,j-1}$, since the number of probes needed to find a key is the number of probes needed to insert it into the table formed by the preceding keys in the surviving insertion order. This gives $\HIT_{m,n}(\max)=\INS_{m,n-1}$. We summarize the remaining full-randomness results in Table~\ref{T-variants}. The insertion, unsuccessful look-up and swap formulas below assume $0\le n<m$, the successful look-up formulas assume $1\le n\le m$, and the deletion formulas assume $1\le n<m$.

\begin{table}[t]
\begin{center}
\renewcommand{\arraystretch}{1.6}
\setlength{\tabcolsep}{5pt}
\begin{tabular}{|cc|}
\hline
\bf Plain linear probing & \bf Hash-ordered linear probing
\\
\hline\\[-7pt]\hline
\multicolumn{2}{|c|}{Looking for the $j$-th inserted key or the key of rank~$r$} \\
$\HIT_{m,n}(j) \EQ\INS_{m,j-1}$
& $\HITH_{m,n}[r] \EQ \HITH_{m,n}(\avg) +\frac{r-(n-1)/2}{m}$
\\ \hline
\multicolumn{2}{|c|}{Maximum expected successful look-up cost} \\
$\HIT_{m,n}(\max) \EQ \INS_{m,n-1}$
& $\HITH_{m,n}(\max) \EQ \HITH_{m,n}(\avg) +\frac{n-1}{2m}$
\\ \hline\\[-7pt]\hline
\multicolumn{2}{|c|}{Looking for an absent key of rank~$r$} \\
$\MIS_{m,n} \EQ \INS_{m,n}$
& $\MISH_{m,n}[r] \EQ \HITH_{m,n+1}(\avg) +\frac{r-n/2}{m}$
\\
$\MIS_{m,n}(\max) \EQ\MIS_{m,n}$
& $\MISH_{m,n}(\max)\EQ \HITH_{m,n+1}(\avg)+\frac{n}{2m}$
\\
$\MIS_{m,n}(\avg) \EQ \MIS_{m,n}$
& $\MISH_{m,n}(\avg) \EQ \HITH_{m,n+1}(\avg)$
\\
\hline\\[-7pt]\hline
\multicolumn{2}{|c|}{Deleting a key currently in the table} \\
$\DEL_{m,n} \EQ \HIT_{m,n}(\avg)+\frac{m}{n}\bigl(\MIS_{m,n}-1\bigr)$
& $\DELH_{m,n} \EQ 1+\INSH_{m,n-1}$
\\
\hline\\[-7pt]\hline
\multicolumn{2}{|c|}{Swaps when inserting a new key of rank~$r$} \\
--
& $\SWPH_{m,n}[r] \EQ \INSH_{m,n}-\HITH_{m,n+1}[r]$
\\
--
& $\SWPH_{m,n}(\max) \EQ \INSH_{m,n}-\HITH_{m,n+1}(\avg)+\frac{n}{2m}$
\\
--
& $\SWPH_{m,n}(\avg) \EQ \INSH_{m,n}-\HITH_{m,n+1}(\avg)$
\\
\hline
\end{tabular}
\end{center}
\vspace*{10pt}
\caption{Expected operation costs, measured by the number of probes or swaps, for the various operations in plain linear probing and hash-ordered linear probing.}\label{T-variants}
\end{table}

{The cancellation property of backward-shift deletion is classical; see Knuth~\cite[Section~6.4]{Knuth1998Book} and Jim{\'e}nez and Mart{\'i}nez~\cite{JiMa18}. The latter also analyze deletion costs and early termination of unsuccessful Robin Hood searches. We include short proofs in our notation.}

\begin{lemma}[Deletions cancel insertions]\label{L-deletion}
    If a key is deleted using backward-shifting, the resulting table is identical to the one obtained by omitting the most recent insertion of that key from the surviving insertion order. This holds for plain linear probing and for the ordered variants described in Section~\ref{S-linear-probing}.
\end{lemma}

\begingroup
\begin{proof}
    {First suppose that the table was built using insertions only.} For plain linear probing, {let~$k'$} be the last inserted key, and suppose $k'\ne k$. {Let~$j$} be its cell. This cell was empty before $k'$ was inserted, so no other key's probe path passes through it. Deleting~$k$ makes the same shifts with or without~$k'$ until the scan stops or reaches~$j$. In the latter case, {let~$i$} be the current hole. The key~$k'$ moves to~$i$ precisely when inserting~$k'$ after the deletion would place it there; otherwise it stays at~$j$. No other key can move after this point, since none passes through~$j$. Thus the deletion commutes with the last insertion. Inductively, it can be moved immediately after the insertion of~$k$, which it undoes.

    For either ordered variant, insertion-order independence allows us to regard~$k$ as inserted last. The priority rule ensures that the first key eligible to fill each hole is precisely the key displaced from that cell by the insertion. Backward shifting therefore returns each displaced key to its previous cell, undoing the insertion. Applying these arguments after each deletion proves the claim for an arbitrary operation sequence.
\end{proof}
\endgroup

We next analyze the expected cost of deletions in plain linear probing. In contrast with successful searches, the expected number of probes needed to delete the $j$-th key inserted into the table does not depend on~$j$. In particular, we get that $\DEL_{m,n}(\max)=\DEL_{m,n}(j)=\DEL_{m,n}(\avg)=\DEL_{m,n}$, for every $1\le j\le n$.

{The following identity appears in Jim{\'e}nez and Mart{\'i}nez~\cite{JiMa18}.}

\begin{lemma}
    \[ \DEL_{m,n} \EQ \HIT_{m,n}(\avg) +\frac mn(\MIS_{m,n}-1)\;. \]
\end{lemma}

\begin{proof}
    {Recall from Definition~\ref{D-occupied-runs} that $\ell_i$ is the number of consecutive occupied cells starting at cell~$i$, until reaching the first empty cell.} {Let~$K$} be the set of keys currently in the table and {let~$k\in K$}. {Let~$\DEL(k)$} be the number of cells probed during the deletion of~$k$, including the number of cells probed during the backward-shifting process. Then,
    \[ \DEL(k)\EQ \ell_{h(k)}+1 \;. \]
    Note that the deletion process does not end when~$k$ is located. The backward-shifting process continues until the first empty cell is encountered. Since $\ell_{h(k)}$ does not depend on the insertion order, the number of probes needed to delete~$k$ does not depend on the order in which the keys in~$K$ are inserted into the table. Under full randomness, its expectation is also the same for all keys of~$K$.

    {Let~$p(k)$} be the position of~$k$ in the table, and {let~$d(k)=(p(k)-h(k))\bmod m$} be the displacement of~$k$. We have
    \[ \ell_{h(k)} \EQ d(k) + \ell_{p(k)} \;.\]
    Summing up over all keys we get
    \[ \sum_{k\in K}\ell_{h(k)} \EQ \sum_{k\in K}d(k) + \sum_{k\in K}\ell_{p(k)} \EQ \Delta + \sum_{i=0}^{m-1}\ell_i\;,\]
    where~$\Delta$, as always, is the total displacement. The equality $\sum_{k\in K}\ell_{p(k)}=\sum_{i=0}^{m-1}\ell_i$ holds as each cell contains at most one item, and if cell~$i$ is empty then $\ell_i=0$.

    Thus,
    \[ \DEL_{m,n} \EQ \frac1n\Exp\left[\sum_{k\in K}(1+\ell_{h(k)})\right] \EQ \frac{\Delta_n+n}{n}
    +\frac1n\Exp\left[\sum_i\ell_i\right] \EQ \HIT_{m,n}(\avg) +\frac mn(\MIS_{m,n}-1)\;.\qedhere
    \]
\end{proof}

\begin{lemma}
    \[ \HITH_{m,n}[r] \EQ 1+\frac{\Delta_{n-1}}m+\frac{r}{m} \EQ \HITH_{m,n}(\avg) +\frac{r-(n-1)/2}{m}\;, \]
    and
    \[ \MISH_{m,n}[r] \EQ 1+\frac{\Delta_n}m+\frac{r}{m} \EQ \HITH_{m,n+1}(\avg) +\frac{r-n/2}{m}\;. \]
\end{lemma}

\begin{proof}
    {Let~$k\in K$} be the key of rank~$r$. As in the alternative proof of Lemma~\ref{L-displacement}, its displacement in hash-ordered linear probing is $c_{h(k)}$ plus the number of smaller keys hashed to $h(k)$. As in the proof of Theorem~\ref{T-recurrence}, $\Exp[c_{h(k)}]=\Delta_{n-1}/m$. The expected number of smaller keys hashed to $h(k)$ is $r/m$. This proves the first equality for $\HITH_{m,n}[r]$. Averaging it over all ranks gives the second equality.

    When looking for a key~$k$ not in the table, the search terminates at the first empty cell or the first cell whose key would be displaced by~$k$ during an insertion. This is exactly the cell in which~$k$ would reside after its insertion. Thus $\MISH_{m,n}[r]=\HITH_{m,n+1}[r]$, proving the second claim.
\end{proof}

{In particular, for either successful or unsuccessful searches in hash-ordered linear probing, the expected costs for any two ranks differ by less than one probe.}

\begin{lemma}
    \[ \DELH_{m,n} \EQ 1+\INSH_{m,n-1} \;. \]
\end{lemma}

\begin{proof}
    When a key~$k$ is deleted, the backward-shifting process ends at the first empty cell or the first cell containing a key with displacement~$0$. By Lemma~\ref{L-deletion}, the resulting table is the table for $K\setminus\{k\}$. All cells between $h(k)$ and the last cell vacated by the deletion remain occupied. Thus the last cell vacated is the first empty cell in the resulting table starting at $h(k)$. The probes performed when deleting~$k$ are therefore the probes that would be performed when inserting~$k$ into the table for $K\setminus\{k\}$, plus one additional probe to terminate the backward-shifting process. Taking expectations gives the claim, independently of the rank of~$k$.
\end{proof}

\begin{lemma}
    \[ \SWPH_{m,n}[r] \EQ \INSH_{m,n} - \HITH_{m,n+1}[r] \;. \]
\end{lemma}

\begin{proof}
    When a key of rank~$r$ is inserted, the insertion probes from its home cell up to the first empty cell. The probes before the cell in which the new key ends up perform no swaps. Starting with that cell, every occupied cell probed contributes one swap, and the final probe of the empty cell does not. The number of swaps is thus the number of insertion probes minus the displacement of the newly inserted key minus~$1$. Taking expectations gives the claim.
\end{proof}

\section{Concluding remarks}\label{S-concl}

We obtained simple analyses of linear probing under full and limited randomness. We believe that these analyses are simpler than the previously published analyses.

This note focused on classical linear probing results. {Recent work on linear probing studies the effects of vacant markers and rebuilding~\cite{BenderEtAl2021,BravermanKuszmaul2024}, non-greedy insertion strategies~\cite{KrapivinKuszmaulWang2026}, and the use of two hash choices~\cite{azarmehr2026powertwochoicelinearprobing}. Zamir~\cite{Zamir2026} studies the tradeoff between probe count and locality in open addressing without reordering. Related recent analyses concern Brent's insertion method~\cite{Kuszmaul2026} and quadratic probing~\cite{HuEtAl2026}.}

\section*{Acknowledgment}

The author would like to thank Ian Munro and Patricio Poblete for sending him a copy of \cite{PobleteMunroCarlsson1987}.
\begingroup
\emergencystretch=1em
\printbibliography
\endgroup

\end{document}